\documentclass[onecolumn,showkeys,aps,prd,nofootinbib]{revtex4}
\usepackage{multirow}

\usepackage[all,knot]{xy}
\xyoption{arc}
\usepackage{graphics,epsfig}

\usepackage{amsfonts}
\usepackage{latexsym}
\usepackage{amsmath,amssymb}
\usepackage{mathtools}
\usepackage{lineno}
\usepackage{bbm}
\usepackage{amsthm}
\usepackage{accents}
\usepackage{graphicx}

\theoremstyle{definition}

\newcommand{\sout}[1]{}
\newcommand{\rsout}[1]{}
\newcommand{\bsout}[1]{}

\newcommand{\esout}[1]{}
\DeclareMathOperator\coker{coker}

\renewcommand{\dj}{d\kern-0.4em\char"16\kern-0.1em}
\newcommand{\Dj}{\mbox{\raise0.3ex\hbox{-}\kern-0.4em D}}

\newcommand{\lc}{\varepsilon}

\newcommand{\ds}{\displaystyle}
\newcommand{\del}{\partial}

\newcommand{\sgn}{\mathop{\rm sgn}\nolimits}
\newcommand{\diag}{\mathop{\rm diag}\nolimits}
\newcommand{\im}{\mathop{\rm im}\nolimits}
\newcommand{\sspan}{\mathop{\rm span}\nolimits}

\newcommand{\celi}{\ensuremath{\mathbb{Z}}}

\newcommand{\realni}{\ensuremath{\mathbb{R}}}
\newcommand{\kompleksni}{\ensuremath{\mathbb{C}}}

\newcommand{\cF}{{\cal F}}
\newcommand{\cG}{{\cal G}}

\newcommand{\cM}{{\cal M}}

\newcommand{\cO}{{\cal O}}

\newcommand{\g}{\mathfrak{g}}
\newcommand{\h}{\mathfrak{h}}

\newcommand{\killing}[2]{ {\langle #1 , #2 \rangle } }
\newcommand{\ubar}[1]{ {\underaccent{\bar}{#1}} }
\newcommand{\one}{\ensuremath{\mathbbm{1}}}

\renewcommand{\geq}{\geqslant}

\begin{document}

\title{Classification and explicit construction of crossed modules}

\author{Petar Petra\v{s}inovi\'c}
 \email{petarp@ipb.ac.rs}
\affiliation{Institute of Physics, University of Belgrade, Pregrevica 118, 11080 Belgrade, Serbia}

\author{Marko Vojinovi\'c}
 \email{vmarko@ipb.ac.rs}
\affiliation{Institute of Physics, University of Belgrade, Pregrevica 118, 11080 Belgrade, Serbia}



\begin{abstract}
Strict Lie $2$-groups, equivalently described as Lie crossed modules, form the algebraic foundation of higher gauge theory framework, which is used in some approaches to quantum gravity. Due to their restrictive axioms, most known examples feature either Abelian component groups or a trivial homomorphism or action between component groups. In this paper, we analyze their linearized structures, differential crossed modules, to address both their classification and explicit construction. We first establish necessary conditions on the component Lie algebras and their action. Then, working in a basis where the homomorphism takes a pseudo-diagonal unit form obtained via singular value decomposition, we solve the system of axioms using the Moore-Penrose inverse, thereby obtaining a general construction algorithm and a rank-based classification. Finally, we illustrate our method by constructing a new class of differential crossed modules with distinct non-Abelian Lie algebras, and nontrivial homomorphism and action.
\end{abstract}

\maketitle

\section{\label{SecI}Introduction}

The quantization of the gravitational field represents one of the main open problems in modern theoretical physics. There are many proposals that aim to address this problem, which have over time grown into vast research areas such as string theory \cite{Polchinski1,Polchinski2}, loop quantum gravity (LQG) \cite{Ashtekar,Thiemann,Rovelli}, noncommutative geometry \cite{DungenSuijlekom2012,ChamseddineConnes2010,Szabo2006}, causal dynamical trianguations \cite{CDTreview1,CDTreview2}, causal set theory \cite{CSTreview}, asymptotic safety \cite{AsymptoticReview}, and so on. Within the context of LQG, there are two main approaches --- the \emph{canonical} quantization method \cite{Thiemann} and the \emph{covariant} quantization method, the latter leading to the so-called \emph{spinfoam models} of quantum gravity \cite{RovelliVidotto}.

Spinfoam models represent a class of theories based on piecewise-flat spacetime manifolds \cite{MikovicVojinovicBook}, and the starting point for their construction is the so-called Plebanski action \cite{Plebanski}, written as a $BF$ theory for some given Lie group $G$, together with suitable simplicity constraints that give rise to appropriate dynamics of the theory. For a nice review of $BF$ theory, with and without constraints, see \cite{BFgravity}. However, the main focus of spinfoam models is the quantization of the gravitational field only, and the methods for their construction are not easy to generalize in order to include matter fields~\cite{SpinfoamFermions}. The underlying issue is that the Plebanski action does not feature tetrad fields as off-shell quantities in the action, which renders the coupling of the matter fields as a nontrivial problem. This issue can be circumvented by generalizing the spinfoam construction using the framework of the so-called \emph{higher gauge theory} (HGT) and higher category theory (for a nice introduction into HGT, see \cite{BaezHuerta} and references therein). The main idea is to describe the symmetry of the theory, not using the ordinary Lie group $G$, but instead using its HGT generalization, called a \emph{$2$-group}, a \emph{$3$-group}, or in general an $n$-group. These algebraic structures give more fine-grained descriptions of symmetry, compared to the ordinary Lie group. Surprisingly, this can be leveraged to introduce the tetrad fields by passing from the $BF$ action to the so-called $2BF$ action, based on a $2$-group. Moreover, by adding a suitable simplicity constraint one can write an action for general relativity which \emph{does} feature tetrad fields as off-shell quantities in the topological sector of the theory \cite{MikovicVojinovic2012}.

Let us describe the above HGT generalization in a bit more detail. The topological $2BF$ action is based on the underlying algebraic notion of a \emph{strict Lie $2$-group}, which is a generalization of the notion of a Lie group, stemming from higher category theory. It is equivalent to the algebraic structure called a \emph{Lie crossed module} --- a pair of Lie groups, $G$ and $H$, together with a homomorphism between them,
\begin{equation} \label{eq:jna2}
\partial : H \to G\,,
\end{equation}
and the action of the group $G$ on itself and on $H$,
\begin{equation} \label{eq:jna3}
\rhd : G \times G \to G\,, \qquad 
\rhd : G \times H \to H\,.
\end{equation}
We use the same symbol $\rhd$ for both maps, since there is no possibility of confusing them. The homomorphism $\partial$ and the action $\rhd$ satisfy certain axioms (see Section \ref{secII} for details), and they make up a Lie crossed module, denoted as
\begin{equation} \label{eq:jna5}
(\; H \stackrel{\partial}{\to}G \; , \;\rhd \;)\,.
\end{equation}
This structure represents  the notion of a $2$-group in the most convenient way for the discussion of the $2BF$ action. A reader interested in further mathematical details may look at additional literature, for example \cite{BaezHuerta,BaezDolan,Radenkovic2019,Radenkovic2022a,Radenkovic2022b,Radenkovic2025,Picken,SaemannWolf2014b,Wang2014}.

For each crossed module, there is an associated \emph{differential} crossed module $(\mathfrak{h} \stackrel{\partial}{\to} \mathfrak{g}, \rhd)$, which we will discuss in detail in the rest of this paper. Here, $\mathfrak{h}$ and $\mathfrak{g}$ are Lie algebras associated to the Lie groups $H$ and $G$ from the crossed module, while $\partial$ and $\rhd$ are maps naturally induced from their counterparts in the crossed module (here we again abuse the notation and use the same symbols for both types of maps, since there is no possibility of confusion). The notion of a differential crossed module should be understood as a linearized counterpart of the crossed module, in the same sense that the Lie algebra is a linearized counterpart of a Lie group.

Just as one can naturally associate a topological $BF$ action to any Lie group \cite{BFgravity}, so one can also naturally associate an action to a Lie $2$-group, called a topological $2BF$ action \cite{GirelliPfeifferPopescu,MikovicMartins}. It is defined as:
\begin{equation} \label{secIIaction}
S_{2BF}^\text{top}=\int_{\cM_4} \langle B\wedge {\cal F}\rangle_\mathfrak{g}+\langle C\wedge {\cal G}\rangle_\mathfrak{h}\,.
\end{equation} 
Here the Lagrange multipliers $B$ and $C$ are $2$- and $1$-forms, valued in Lie algebras $\mathfrak{g}$ and $\mathfrak{h}$, respectively. The field strengths $\cF$ and $\cG$ are $2$- and $3$-forms, defined as
\begin{equation}
\mathcal{F}=d\alpha + \alpha \wedge \alpha -\partial \beta, \quad \mathcal{G}=d\beta + \alpha\wedge^{\rhd} \beta. 
\end{equation}
They are called \emph{fake curvatures} for the connection $1$-form $\alpha$ and the connection $2$-form $\beta$, also valued in algebras $\mathfrak{g}$ and $\mathfrak{h}$, respectively. The pair $(\alpha, \beta)$ represents a $2$-connection on a principal $2$-group bundle over the manifold $\cM_4$, while the pair $(\cF,\cG)$ represents the corresponding $2$-curvature. The components of the $2$-curvature are called fake because of the extra term $\partial\beta$ in $\cF$. Bilinear forms $\langle\_\, ,\_\rangle_{\mathfrak{g}}$ and $\langle\_\, ,\_\rangle_{\mathfrak{h}}$ are assumed to be symmetric, nondegenerate and $G$-invariant, and they map a pair of algebra elements into a real number. For a more detailed explanation of the notation, together with some illustrative examples, see Appendix B in \cite{Stipsic2025b}. The notation used in this paper follows the notation introduced there.

In physics, we are usually more interested in non-topological theories, which have local, propagating degrees of freedom. One can transform the $2BF$ action into a non-topological action by adding terms known as simplicity constraints for the Lagrange multipliers $B$ and $C$. By far the most interesting example is the $2BF$ action corresponding to general relativity, obtained by adding simplicity constraints to the $2BF$ action of the Poincar\'e $2$-group \cite{MikovicVojinovic2012}. The Poincar\'e $2$-group is defined by the following choice 
\begin{equation}
G=SO(3,1)\,, \qquad H=\realni^4\,,
\end{equation}
where $\rhd$ is a natural action of $SO(3,1)$ on $\realni^4$, and the homomorphism $\partial$ is trivial. The $2$-connection $(\alpha, \beta)$ is given by the algebra-valued differential forms
\begin{equation}
\alpha=\omega^{ab}M_{ab}\,, \qquad \beta = \beta^a P_a\,,
\end{equation}
where $\omega^{ab}$ is the spin connection, while $M_{ab}$ and $P_a$ are the generators of algebras $\mathfrak{so}(3,1)$ and $\realni^4$, respectively. Here the indices $a,b$ take values $0,\dots,3$. The action $\rhd$ of $\mathfrak{so}(3,1)$ on $\realni^4$ is then defined by the action on the generators, $M_{ab}\rhd P_c = \eta_{[bc} P_{a]}$, where $\eta_{ab}= \diag(-1,+1,+1,+1)$ is the Minkowski metric. The corresponding $2$-curvature is given by
\begin{equation}
{\cal F} = (\mathrm{d} \omega^{ab} + {\omega^a}_c\wedge\omega^{cb} )M_{ab} \equiv R^{ab}M_{ab} \,,\qquad {\cal G} = (\mathrm{d}\beta^a + {\omega^a}_b \wedge \beta^b)P_a \equiv \nabla\beta^a P_a \,. \label{eq:krivinezapoenc}
\end{equation}
Note that, since $\del$ is trivial, the fake curvature is the same as ordinary curvature. Using the bilinear forms
\begin{equation}
\killing{M_{ab}}{M_{cd}}_{\mathfrak{g}} = \eta_{a[c} \eta_{bd]} \,, \qquad \killing{P_a}{P_b}_{\mathfrak{h}} = \eta_{ab}\,,
\end{equation}
one can rewrite the $2BF$ action (\ref{secIIaction}) for the Poincar\'e $2$-group as
\begin{equation}\label{eq:GravityTopoloski}
S_{2BF}^\text{top} = \int_{\cM_4} B^{ab}\wedge R_{ab} + e_a \wedge \nabla\beta^a \,. 
\end{equation}
Here the Lagrange multiplier $1$-form $C^a$ has been reinterpreted as the tetrad $1$-form $e^a$, since they have the same transformation properties. Finally, in order to obtain general relativity, the topological action (\ref{eq:GravityTopoloski}) can be deformed by adding the simplicity constraint term to $S_{2BF}^\text{top}$:
\begin{equation}\label{eq:GravityVeza}
S_{2BF}^{GR} = \int_{\cM_4} B^{ab}\wedge R_{ab} + e_a \wedge \nabla\beta^a - \lambda_{ab} \wedge \Big( B^{ab}-\frac{1}{16\pi l_p^2}\varepsilon^{abcd} e_c \wedge e_d \Big) \,.
\end{equation}
Here $\lambda_{ab}$ is a new Lagrange multiplier $2$-form, while $l_p$ is the Planck length. All fields in the theory are fixed by algebraic equations of motion of $S_{2BF}^{GR}$, except for the tetrads, which instead satisfy a differential equation of motion
\begin{equation}
 \varepsilon_{abcd} R^{bc} \wedge e^d=0\,.
\end{equation}
Expressed in components, and using the standard relation between the tetrads and the metric $g_{\mu\nu} = \eta_{ab} e^a{}_\mu e^b{}_\nu$, this equation reduces to the vacuum Einstein field equation $R_{\mu\nu}-\frac{1}{2}g_{\mu\nu}R = 0$. Therefore, the action (\ref{eq:GravityVeza}) is classically equivalent to general relativity. See \cite{MikovicVojinovic2012} for the detailed analysis of equations of motion.

The above example illustrates how one can leverage the structure of a $2$-group to construct an action for a physically relevant theory, namely general relativity. One can further use the notions of $3$- and $4$-groups to extend the above result, and formulate a theory of gravity coupled to the full Standard Model of elementary particles, see \cite{Radenkovic2019,Stipsic2025a,Stipsic2025b,MV2020,Radenkovic2022b,Radenkovic2025,Stipsic2026,Radenkovic2020,Radenkovic2022a,Djordjevic2023} for details. Other models, describing various different physical theories, can also be constructed using the HGT formalism \cite{SWY2021a,SWY2021b,HNY2020,HNY2021,HNY2021b,HNY2021c,Girelli2021,GirreliPfeiffer2004,Asante2020,JurcoEtal2005,SaemannWolf2014b,JurcoSaemannWolf2016,SaemannWolf2017,Li2019}. All these results lead us to the main motivation for this paper --- in order to successfully apply the structure of a $2$-group for building a physical theory, we study two arguably most relevant questions:
\begin{itemize}
\item the classification of $2$-groups, and
\item the explicit construction of $2$-groups.
\end{itemize}
The first question arises as a natural next step to the classification of Lie groups. Namely, one can regard the space of ordered pairs $(H,G)$, where $H$ and $G$ are arbitrary Lie groups. However, not every element of this space makes up a $2$-group, at least for the nontrivial choices of the maps $\partial$ and $\rhd$. As we shall see in what follows, the axioms of the $2$-group structure are quite restrictive, and it is important to classify which pairs $(H,G)$ can in fact be promoted to a $2$-group, and which cannot. The resulting classification then also defines the space of physical theories whose symmetry can be described via a $2$-group.

The second question arises from the need to discuss nontrivial examples of $2$-groups, in the sense that (i) both component groups are non-Abelian and mutually different, and (ii) both the action $\rhd$ and the homomorphism $\partial$ act nontrivially. Namely, in all known examples of $2$-groups, either the requirement (i) or (ii) is not satisfied, which means that known examples of $2$-groups are of limited value for the purpose of providing a physical interpretation of $\partial$ and $\rhd$ maps. Thus, it is important to develop a general method and criteria for the construction of nontrivial examples of $2$-groups, since these examples can provide further insight into the fine-grained structure of the symmetry of the corresponding physical theory. This can be also relevant in the context of the two Noether theorems, as well as the Coleman-Mandula theorem, and similar results relying on the notion of symmetry.

The layout of the paper is as follows. In Section \ref{secII} we give a basic overview and definitions of the notions of $2$-categories, $2$-groups, and crossed modules. We also list examples of $2$-groups that are known in the literature. In Section \ref{secIII} we define the notion of a differential crossed module (a HGT analog of a Lie algebra for a given Lie group), discuss the set of its axioms, and prove a theorem which (i) provides insight into the relation between the Lie algebras $\h$ and $\g$, and (ii) restricts the domain and codomain of the action $\rhd$. The theorem is the first main result of the paper, establishing necessary conditions for the classification of $2$-groups, in the sense of the first question above. Section \ref{secIV} is devoted to the algorithm for explicit construction of $2$-groups and represents the second main result of the paper, in the sense of the second question above. It establishes the sufficient conditions for the classification and the method for construction of $2$-groups, by analyzing the axioms in a specially chosen basis, adapted to the homomorphism $\partial$. Section \ref{secV} summarizes the classification, applying the results of the previous two Sections. Finally, in Section \ref{secVI} we demostrate our algorithm by explicitly constructing an example of a $2$-group with both non-Abelian component groups, as well as nontrivial maps $\partial$ and $\rhd$. This represents the third main result of the paper. In Section \ref{secVII} we give our concluding remarks and potential topics for future research. The Appendices contain summaries of some mathematical results used in the main text.

\section{\label{secII}Review of 2-categories, 2-groups and crossed modules}

In this Section, we introduce the concept of higher groups, specifically $2$-groups, and the corresponding structures of a $2$-category and a crossed module. We provide the necessary definitions, notation, and the set of axioms for each structure. We also review some known examples of $2$-groups present in the literature.

\subsection{Definitions and axioms}

A category is a structure that consists of elements, called \emph{objects}, and \emph{morphisms} --- maps between those objects, subject to a certain set of axioms. With this in mind, a group can be defined as a category with a single object, while all morphisms are invertible. These notions can be generalized using the so-called \emph{categorical ladder} to the constructs of \emph{higher category theory}. For our purposes, the main structures of interest are a 2-category and a 2-group. For a nice review, see \cite{BaezHuerta,Picken,Wang2014} and references within.

A strict 2-category is an algebraic structure $(\cO,\cM_1,\cM_2)$, consisting of the following:
    \begin{itemize}
        \item A set of objects, $\cO$, whose elements we denote as $x,y,z,\dots \in \cO$.
        \item A set of 1-morphisms, $\cM_1$, whose elements are morphisms which map between objects, $f : x \to y$. Representing graphically objects as points, a morphism is represented as an arrow connecting them:
          \[
          \xymatrix{ y \bullet & \bullet x \ar@/_0.5pc/[l]_{f}} \,.
          \]
        \item A set of 2-morphisms, $\cM_2$, whose elements are morphisms which map between 1-morphisms, $\alpha : f \to g$. Graphical representation of 2-morphisms is usually denoted by a double arrow connecting two 1-morphism arrows:
          \[
          \xymatrix{y \bullet && \bullet x\ar@/^2.5ex/[ll]^{g}="g1"\ar@/_2.5ex/[ll]_{f}="g2"\ar@{=>}^{\alpha} "g2"+<0ex,-2.5ex>;"g1"+<0ex,2.5ex>} \,.
          \]
Obviously, the two 1-morphisms $f$ and $g$ both need to map between the same two objects $x$ and $y$ for the 2-morphism $\alpha$ to be well defined.
    \end{itemize}

\bigskip

Two 1-morphisms can be \emph{horizontally composed} in a well-established fashion, just as in a category:
\[
\xymatrix{
   z \bullet 
&& \bullet y \ar@/_1pc/[ll]_{f}
    && \bullet x \ar@/_1pc/[ll]_{g}
}
\quad = \quad
\xymatrix{
   z \bullet 
&& \bullet x \ar@/_1pc/[ll]_{fg}.
}
\]
In the case of 2-morphisms, there are two distinct ways of composition. The \emph{horizontal composition} of 2-morphisms is inherited from 1-morphisms, and can be represented as:
\[
  \xymatrix{
  z \bullet
&&y \bullet
  \ar@/_2.5ex/[ll]_{f_1}="g1"\ar@/^2.5ex/[ll]^{f'_1}="g2"
  \ar@{=>}^{\alpha_1} "g1"+<0ex,-2.5ex>;"g2"+<0ex,2.5ex>
&& \bullet x
  \ar@/_2.5ex/[ll]_{f_2}="g1"\ar@/^2.5ex/[ll]^{f'_2}="g2"
  \ar@{=>}^{\alpha_2} "g1"+<0ex,-2.5ex>;"g2"+<0ex,2.5ex>
}
\quad =\quad
\xymatrix{
 z \bullet
&& \bullet x
\ar@/_3ex/[ll]_{f_1 f_2}="g1"
\ar@/^3ex/[ll]^{f'_1 f_2'}="g3"
\ar@{=>}^{\alpha_1\circ\alpha_2} "g1"+<-1ex,-2ex>;"g3"+<-1ex,2ex>
}.
\]
In addition to this, there is also the \emph{vertical composition} of 2-morphisms, which can be graphically represented as:
\[
\xymatrix{
   y \bullet && \bullet x
  \ar@/_5ex/[ll]_{f}="g1"
  \ar[ll]_(0.65){f'}
  \ar@{}[ll]|{}="g2"
  \ar@/^5ex/[ll]^{f''}="g3"
  \ar@{=>}^{\alpha} "g1"+<0ex,-2ex>;"g2"+<0ex,0.5ex>
  \ar@{=>}^{\alpha'} "g2"+<0ex,-0.5ex>;"g3"+<0ex,2ex>
}
\quad =\quad
\xymatrix{
y \bullet
&&\bullet x
\ar@/_3ex/[ll]_{f}="g1"
\ar@/^3ex/[ll]^{f''}="g3"
\ar@{=>}^{\alpha'\cdot\alpha} "g1"+<-1ex,-2ex>;"g3"+<-1ex,2ex>
}.
\]

The algebraic structure introduced above must satisfy the following axioms to be a strict 2-category:

\begin{itemize}
    \item A composition of 1-morphisms is associative, and every object $x$ has a 1-morphism serving as identity for composition:
    \[
\xymatrix{x \bullet &
\bullet x \ar@/_0.5pc/[l]_{1_x}
}.
\]
    \item A horizontal composition of 2-morphisms is associative, and there exists a 2-morphism serving as identity for horizontal composition:
\[
  \xymatrix{
x \bullet 
&& \bullet x
\ar@/^2.5ex/[ll]^{1_x}="g1"\ar@/_2.5ex/[ll]_{1_x}="g2"
\ar@{=>}^{1_{1_x}} "g2"+<0ex,-2.5ex>;"g1"+<0ex,2.5ex>
}.
\]
\item A vertical composition of 2-morphisms is associative, and every 1-morphism has a 2-morphism serving as identity for vertical composition:
    \[
  \xymatrix{
y \bullet 
&& \bullet x
\ar@/^2.5ex/[ll]^{f}="g1"\ar@/_2.5ex/[ll]_{f}="g2"
\ar@{=>}^{1_f} "g2"+<0ex,-2.5ex>;"g1"+<0ex,2.5ex>
}.
\]
\item Finally, a vertical and horizontal composition of 2-morphisms must obey the \emph{interchange law},
represented graphically as
\[
\xymatrix{
  x \bullet 
&& y \bullet
  \ar@/_4ex/[ll]_{f_1}="g1"
  \ar[ll]_(0.65){f'_1}
  \ar@{}[ll]|{}="g2"
  \ar@/^4ex/[ll]^{f''_1}="g3"
  \ar@{=>}^{\alpha_1} "g1"+<0ex,-2ex>;"g2"+<0ex,0.5ex>
  \ar@{=>}^{\alpha'_1} "g2"+<0ex,-0.5ex>;"g3"+<0ex,2ex>
&&  \bullet z
  \ar@/_4ex/[ll]_{f_2}="h1"
  \ar[ll]_(0.65){f'_2}
  \ar@{}[ll]|{}="h2"
  \ar@/^4ex/[ll]^{f''_2}="h3"
  \ar@{=>}^{\alpha_2} "h1"+<0ex,-2ex>;"h2"+<0ex,0.5ex>
  \ar@{=>}^{\alpha'_2} "h2"+<0ex,-0.5ex>;"h3"+<0ex,2ex>
},
\]
so that it defines an unambiguous 2-morphism, in the sense that the two ways one can read this diagram are equivalent to each other. In other words, the interchange law can be written as:
    \[
(\alpha'_1 \cdot \alpha_1) \circ (\alpha'_2 \cdot \alpha_2) 
= (\alpha'_1 \circ \alpha'_2) \cdot (\alpha_1 \circ \alpha_2).
\]

\end{itemize}

\bigskip

Given the above definition of a strict 2-category, we can now succinctly define the notion of a 2-group --- a 2-group is a strict 2-category with only a single object, and whose morphisms and 2-morphisms are all invertible. Unpacking this definition, a 2-group has the following properties:
    \begin{itemize}
        \item morphisms form a group with respect to the horizontal composition as a group operation,
        \item 2-morphisms form a group with respect to the horizontal composition as a group operation,
    \item 2-morphisms form a groupoid under the vertical composition, since the pair $(\cM_1,\cM_2)$ itself forms a category, and all its morphisms (elements of $\cM_2$) are invertible,
    \item the interchange law ties the horizontal and vertical composition of 2-morphisms.
    \end{itemize}
One can show (see, for example, \cite{BaezHuerta}) that the 2-group is equivalent to another algebraic structure, called a \emph{crossed module}, denoted as $(H \stackrel{\partial}{\to} G, \rhd)$, where we have the following:
    \begin{itemize}
        \item $G$ and $H$ are groups.
        \item The map $\partial: H \to G$ is a group homomorphism,
          \begin{equation} \label{sec2A1}
            (\forall h,h' \in H)\qquad \partial(h h')=(\partial h) (\partial h') \,.
          \end{equation}
        \item The map $\rhd : G \times G \to G$ is an action of $G$ on itself, defined as a conjugation,
\begin{equation}
\label{sec2A2}
(\forall g,g' \in G) \qquad g \rhd g' \equiv g g' g^{-1} \,.
\end{equation}
\item The map $\rhd : G \times H \to H$ is a smooth left action of $G$ on $H$ via automorphisms. Namely, for every $g\in G$, the action $(g \rhd )$ is an automorphism in $H$, $(g \rhd) \in Aut(H)$.  Therefore, the following homomorphism rule must be satisfied: 
\begin{equation}
    \label{sec2A3}
     (\forall g \in G)(\forall h, h' \in H) \qquad  g \rhd (hh') = (g \rhd h)  (g \rhd h')  \,.
\end{equation}
In addition to this, the smoothness requirement represents a relation between the multiplication in $G$ and the action $\rhd$ of $G$ on $H$, since the action $\rhd$ maps each element $g \in G$ to an element of $Aut(H)$, so we have:
\begin{equation}
    \label{sec2A4}
     (\forall g, g' \in G)(\forall h \in H) \qquad  (g g') \rhd h = g \rhd (g' \rhd h) \, .
\end{equation}
Note that we use the same symbol $\rhd$ for both the action of $G$ on itself and on $H$ for notational simplicity, since no confusion can arise.
    \end{itemize}

Given all of the above, the structure $(H \stackrel{\partial}{\to} G, \rhd)$ will constitute a crossed module if the following two axioms hold:
\begin{itemize}
\item $G$-equivariance of $\rhd$:
  \begin{equation} \label{sec2A5}
    (\forall g\in G)(\forall h\in H)\qquad g\rhd (\partial h) = \partial (g\rhd h) \,,
  \end{equation}
\item Peiffer identity:
\begin{equation}
    \label{sec2A6}
    (\forall h,h' \in H)\qquad (\partial h)\rhd h'= h h' h^{-1}\,.
\end{equation}
\end{itemize}
    
The equivalence between a 2-group and a crossed module is useful, since the problem of classification of 2-groups can be reduced to the problem of classification of crossed modules. In this work, we will exploit precisely this relationship.


\subsection{Known examples of 2-groups}
\label{secIIb}
We will now review some examples from the literature \cite{BaezHuerta}. Throughout the examples, one often refers to the \emph{trivial} homomorphism $\partial$ and the \emph{trivial} action $\rhd$. The trivial homomorphism is defined so that it always maps everything into the neutral element of $G$, while the trivial action is defined as an action that maps an element of $H$ back to itself, for every element of $G$. In other words,
\begin{equation} \label{eq:trivialMapsDef}
\partial h = 1_G\,, \qquad g \rhd h = h\,,
\end{equation}
for all $g\in G$ and $h \in H$.

We do not aim to list all known examples of 2-groups, but by far the most well-known examples include the following:
\begin{itemize}
\item The 2-group of shifted Abelian groups:
$G$ is the trivial group, $\partial$ is necessarily the trivial homomorphism, $\rhd$ is necessarily the trivial action, so $H$ must be an Abelian group.
\item\ The isometry 2-group: $H$ is an arbitrary vector space with a metric, regarded as an Abelian group with respect to addition of vectors, and $G$ is the isometry group of the metric of $H$. The homomorphism $\partial$ is chosen to be trivial, and the action $\rhd$ is a natural representation of isometry transformations on vectors.
\item The Poincar\'e 2-group: a special case of the previous example, discussed in the Introduction. $G$ is the Lorentz group, $SO(3,1)$. $H$ is the Minkowski space, $\mathbb{R}^{4}$, regarded as an Abelian group with respect to addition of vectors. The action $\rhd$ is a vector representation of $G$ on $H$, and the homomorphism $\partial$ is trivial. Here, 1-morphisms are elements of the Lorentz group, while 2-morphisms are elements of the Poincar\'e group.
\item The Euclidean 2-group: similarly to the Poincar\'e 2-group, it is constructed by choosing the isometry group $G = SO(n)$ of the $n$-dimensional Euclidean space $H = \mathbb{R}^n$, with a trivial homomorphism and an action $\rhd$ as a natural vector representation of $SO(n)$.
\item Tangent 2-group: $G$ is an arbitrary Lie group, $H$ is Lie algebra $\mathfrak{g}$ of the group $G$, considered as a vector space, $\rhd$ is the adjoint representation and $\partial$ is the trivial homomorphism.
\item 2-group of inner automorphisms: $G$ is an arbitrary Lie group, $H=G$, $\partial$ is the identity homomorphism and $\rhd$ is conjugation.
\item 2-group of automorphisms:  $H$ is an arbitrary Lie group, $G=Aut(H)$, $\partial: H \to Aut(H)$ assigns to each element from $H$ the corresponding conjugation operation by that element, $\rhd$ is the action of the automorphism.
\end{itemize}

Note that, in most of the above examples, the homomorphism $\partial$ is chosen to be trivial, with only the final two examples featuring a nontrivial choice (one of which is the identity). Specifically, both examples in which both $\partial$ and $\rhd$ act in a nontrivial manner have been constructed for very specific choices of groups $G$ and $H$, namely $G = H$ and $G = Aut(H)$. To the best of our knowledge, there are no known examples of ``genuine'' 2-groups that feature independent choices for $G$ and $H$, with both the homomorphism and the action acting nontrivially. The main purpose of our paper is to study the crossed module structure in greater detail, to facilitate the construction of these fully nontrivial examples of crossed modules and, consequently, of 2-groups. As we shall see in the next Section, such constructions will become fairly straightforward, and we will explicitly construct one novel ``genuine'' example in Section \ref{secV}.

\section{\label{secIII}Differential crossed modules}

In what follows, we define the differential crossed module and analyze its structure. We begin by introducing the notion of a differential crossed module and the system of axioms it must satisfy, derived from the properties of crossed modules. We then prove a theorem that provides necessary conditions for the classification of differential crossed modules.

The linearized structure of the crossed module is a structure called a \emph{differential cross module} $(\mathfrak{h} \stackrel{\partial}{\to} \mathfrak{g}, \rhd)$ which consists of:
   \begin{itemize}
        \item The Lie algebras $\mathfrak{g}$ and $\mathfrak{h}$, corresponding to the Lie groups $G$ and $H$,
        \item A homomorphism $\partial : \mathfrak{h} \to \mathfrak{g}$,
        \item An action $\rhd$ of algebra $\mathfrak{g}$ onto $\mathfrak{h}$ and itself.
    \end{itemize}

As a linearized structure, derived from a crossed module, a differential crossed module must satisfy the following axioms, which are direct consequences of the axioms and properties of the crossed module, given by equations \eqref{sec2A1}-\eqref{sec2A6}, respectively:
\begin{itemize}
\item homomorphism:
  \begin{equation} \label{0Axiom}
        (\forall h,h' \in \mathfrak{h})\quad \partial [h,h'] = [\partial h,\partial h']\,,
    \end{equation}
        \item adjoint action:
        \begin{equation}
        \label{1Axiom}
        (\forall g,g' \in \mathfrak{g})\quad g' \rhd g=[g',g]\, ,
        \end{equation}
        \item $\mathfrak{h}$-distributivity:
        \begin{equation}
        \label{4Axiom}
        (\forall g \in \mathfrak{g} \,,  \forall h,h' \in \mathfrak{h})\quad g \rhd[h,h']=[g\rhd h,h']+ [h, g\rhd h']\, ,
        \end{equation}
        \item $\mathfrak{g}$-distributivity:
        \begin{equation}
        \label{5Axiom}
        (\forall g,g' \in \mathfrak{g} \,,  \forall h \in \mathfrak{h})\quad [g,g']\rhd h = g\rhd(g'\rhd h)- g'\rhd(g\rhd h) \,,
        \end{equation}
        \item $\mathfrak{g}$-equivariance:
        \begin{equation}
        \label{2Axiom}
        (\forall h \in \mathfrak{h}, \forall g \in \mathfrak{g})\quad \partial(g\rhd h)=g\rhd \partial h \,,
        \end{equation}
        \item Peiffer identity:
        \begin{equation}
        \label{3Axiom}
        (\forall h,h' \in \mathfrak{h})\quad \partial h \rhd h'=[h,h']\,.
        \end{equation}
\end{itemize}
Here $[ \_\, , \_ ]$ is the Lie bracket, denoting the commutator of either the algebra $\mathfrak{g}$ or $\mathfrak{h}$, depending on its arguments.

In order to further study differential crossed modules, it is convenient to recall the following standard definitions:
\begin{itemize}
\item The \emph{image} of the homomorphism $\partial$, denoted $\operatorname{im}\partial$, is a subset of $\mathfrak{g}$ obtained when $\partial$ acts on $\mathfrak{h}$. The dimension of the image is called the \emph{rank} of the homomorphism, denoted as $r$.

\item The \emph{kernel} of $\partial$, denoted $\operatorname{ker}\partial $, is a subset of $\mathfrak{h}$ that $\partial$ maps to zero in $\mathfrak{g}$. The dimension of the kernel is called the \emph{nullity} of the homomorphism.

\item The \emph{cokernel} of $\partial$, denoted $\coker{\partial}$, is the quotient space $\mathfrak{g}/ \operatorname{im}\partial$.
\end{itemize}
Given the above definitions, the following lemma (see \cite{Wagemann2005} for proof) provides the relations between these spaces:

\noindent\textbf{Lemma.} To each differential crossed module $(\mathfrak{h} \stackrel{\partial}{\to} \mathfrak{g}, \rhd)$ one can associate a four term exact sequence:
    \begin{equation}
        \label{lemma11}
        0 \quad \rightarrow \quad \ker\partial\quad \rightarrow\quad \mathfrak{h}\quad \rightarrow\quad \mathfrak{g}\quad \rightarrow\quad \coker\partial\quad \rightarrow\quad 0 \,.
    \end{equation}
At this point, we are ready to formulate the following theorem:

\noindent\textbf{Theorem.} Let $(\mathfrak{h} \stackrel{\partial}{\to} \mathfrak{g}, \rhd)$ be a differential crossed module, satisfying the properties (\ref{0Axiom})-(\ref{3Axiom}). Further, denote the dimensions of algebras $\mathfrak{h}$ and $\mathfrak{g}$ as $q$ and $p$, respectively, so that the rank of homomorphism $\partial$ is $r\leqslant \min \{q,p\}$. According to the definitions of the kernel, image, and cokernel, Lie algebras $\mathfrak{h}$ and $\mathfrak{g}$ can always be decomposed, as vector spaces, into the form:
\begin{equation}
\label{decomposition}
  \mathfrak{h}= \mathfrak{o}_{r}\, \oplus \,  \operatorname{ker} \partial \,, \qquad
  \mathfrak{g}=\operatorname{im}\partial\, \oplus \, \operatorname{coker}\partial\,,
\end{equation}
where $\mathfrak{o}_{r}\cong \mathfrak{h}/\ker\partial$ is a quotient space of the vector space $\mathfrak{h}$ over $\ker \partial$, and $\oplus$ stands for direct sum of vector subspaces. Then, the following statements must hold:
\begin{enumerate}
    \item $\operatorname{im}\partial$ is an ideal in $\g$ of dimension $r$,
    \item  $\operatorname{ker}\partial$ is an Abelian ideal in $\h$ of dimension $q-r$,
    \item the restrictions of the action $\rhd \, : \mathfrak{g}\times \mathfrak{h} \to \mathfrak{h}$ onto the following domains and codomains,
    \begin{equation}
    \label{resT1}
        \rhd : \operatorname{im}\partial \times \ker \partial \to \mathfrak{h} \,,
    \end{equation}
and
    \begin{equation}
    \label{resT2}
        \rhd : \mathfrak{g} \times \ker \partial \to \mathfrak{o}_r \,,
    \end{equation}
    are trivial.
\end{enumerate}

\begin{proof}
We will prove the theorem in three steps, corresponding to the three parts of the statement.
\begin{enumerate}
\item To prove that $ \operatorname{im}\partial $ is an ideal, we use the homomorphism and $\g$-equivariance properties. 
  Let $g_1,g_2 \in \operatorname{im}\partial $, which means that there exist some $h_1,h_2 \in \mathfrak{o}_r$ such that $g_1=\partial h_1$ and $g_2=\partial h_2$. Then, according to homomorphism property, we have:
\begin{equation}
[g_1,g_2]=[\partial h_1, \partial h_2 ] \stackrel{\eqref{0Axiom}}{=} \partial [h_1,h_2] \in \operatorname{im}\partial \,.
\end{equation}
Therefore, $\operatorname{im}\partial $ is a subalgebra. To prove that it is also an ideal, choose an element $g_0 \in \operatorname{im}\partial $ and $g\notin \operatorname{im}\partial $. This means that there exists $h\in \mathfrak{o}_r$ such that $g_0=\partial h$. Next, let us evaluate the Lie bracket of $g$ and $g_0$. Using the $\g$-equivariance property, we have:
\begin{equation}
[g,g_0] = [g,\partial h] \stackrel{\eqref{2Axiom}}{=}\partial(g\rhd h)\in \operatorname{im}\partial\,.
\end{equation}
Therefore,  we have $[\g,\operatorname{im}\partial]\subseteq \operatorname{im}\partial $, which means that $\operatorname{im}\partial$ is an ideal in $\g$. Its dimension is obviously the rank $r$ of $\partial$. 

\item To prove that $ \ker\partial$ is an Abelian ideal, we use the Peiffer identity. Note that, by definition, if $h \in \ker \partial$ then $\partial h=0$. Then, for all $h' \in \mathfrak{h}$ we have:
\begin{equation} \label{eq:centerH}
[h,h'] \stackrel{\eqref{3Axiom}}{=} \partial h \rhd h' = 0\,.
\end{equation}
Therefore, we have $[\h, \ker\partial ] = 0 $, so $\ker\partial$ is both Abelian and an ideal. Its dimension is obviously $\dim\h - \dim \mathfrak{o}_r = q-r$, since the quotient space $\mathfrak{o}_r$ has the same dimension as $\operatorname{im}\partial $ which is the rank $r$, according to the rank-nullity theorem.

\item To prove that the restriction $\rhd : \operatorname{im}\partial \times \ker \partial \to \mathfrak{h}$ is trivial, we will once again use the Peiffer identity. For all $g \in \operatorname{im}\partial$, there exists $h'\in \mathfrak{o}_r$ such that $g=\partial h'$. Then, for all $h \in \ker \partial$ we have
\begin{equation}
    g \rhd h = \partial h' \rhd h \stackrel{\eqref{3Axiom}}{=} [h',h] = 0 \, ,
\end{equation}
since $\ker \partial$ is an Abelian ideal. Therefore, this restriction is trivial.

To prove that the restriction $\rhd : \mathfrak{g} \times \ker \partial \to \mathfrak{o}_r$ is trivial, we will use $\mathfrak{g}$-equivariance. Let $g \in \mathfrak{g}$ and $h \in \ker \partial$. Then, we have:
\begin{equation}
    \partial (g\rhd h) \stackrel{\eqref{2Axiom}}{=} g \rhd \partial h = g \rhd 0 = 0 \, .
\end{equation}
This shows that for all $g\in \mathfrak{g}$ and all $h\in \ker \partial$ we have that $g\rhd h \in \ker \partial$. Therefore, since the codomain of $\rhd$ is also restricted to $\mathfrak{o}_r$, which is complement to $\ker\partial$, this restriction is also trivial. This completes the proof of the theorem. \qedhere
\end{enumerate} 
\end{proof}
The main takeaway of the Theorem is that the axioms of a differential crossed module impose restrictions on the structure of the Lie algebras $\mathfrak{g} $ and $\mathfrak{h}$, as well as the action $\rhd$. Specifically, one cannot choose $\g$ and $\h$ completely arbitrarily, if one is to satisfy the axioms. According to the Theorem, the image of $\partial$, which is an ideal in $\g$, \emph{must be of the same dimension} as the quotient space $\mathfrak{o}_r$ in $\h$, while the remainder of $\h$ is an Abelian ideal $\ker\partial$. If the algebras $\g$ and $\h$ do not share this key property, one cannot use them to construct a differential crossed module.

One should also note that the criteria stated in the Theorem represent \emph{necessary} conditions for the construction of a differential crossed module, but they are not \emph{sufficient}. In the following section, we will study the axioms in more detail, using the basis-dependent techniques, which will reveal further requirements that $\g$, $\h$, $\partial$ and $\rhd$ must satisfy in order to form a differential crossed module. These further requirements will be both necessary and sufficient. In other words, the next section presents an algorithm for solving the system of axioms, in order to explicitly construct a differential crossed module.

After presenting the algorithm, in Section \ref{secV} we apply it to construct an example of a ``genuine'' differential crossed module. Back in Section \ref{secII} the notion of a ``genuine'' crossed module has been introduced. In the language of differential crossed modules, this corresponds to the following set of requirements:
\begin{itemize}
\item[(i)] Algebras $\g$ and $\h$ are both non-Abelian, and mutually different.
\item[(ii)] The homomorphism $\partial$ is not trivial.
\item[(iii)] The action $\rhd$ is not trivial.  
\end{itemize}
We note that, as a consequence of (\ref{eq:trivialMapsDef}), at the level of a differential crossed module, the homomorphism and the action are called trivial if
\begin{equation}
\partial h = 0_\g \,, \qquad g \rhd h = h\,,
\end{equation}
for all $g\in \g$ and $h \in \h$.

\section{\label{secIV}Algorithm for construction of a differential crossed module}
\label{sec:sns}
In order to explicitly classify differential crossed modules, we turn our attention to the set of axioms (\ref{0Axiom})-(\ref{3Axiom}), rewrite them in a convenient basis, and impose them one by one, in order to algorithmically specify a differential crossed module.

We begin by choosing the bases in $\g$ and $\h$, and expressing everything in these bases. Denote the basis vectors $\tau_{\alpha} \in \mathfrak{g}$ and $t_{a} \in \mathfrak{h}$, where $\alpha=1,2 \ldots p$ and $a=1,2 \ldots, q$, so that $\mathfrak{g}=\operatorname{span} \{\tau_{\alpha}\}$ and $\mathfrak{h}=\operatorname{span} \{t_{a}\}$. Then we introduce the structure constants for $\g$ and $\h$ as the coefficients in the following Lie brackets:
\begin{equation}
\label{basis}
    [\tau_{\alpha},\tau_{\beta}]=\tilde{f}_{\alpha \beta}{}^{\gamma} \,\tau_{\gamma} \,, \qquad [t_{a},t_{b}]=f_{ab}{}^{c} \,t_{c}  \,.
\end{equation}
By definition, $\tilde{f}_{\alpha \beta}{}^{\gamma}$ and $f_{ab}{}^{c}$ are antisymmetric in lower indices. Additionally, they must satisfy the corresponding Jacobi identities,
\begin{equation}
    \label{jacobiG}
    \tilde{f}_{\alpha \beta}{}^{\gamma}\, \tilde{f}_{\lambda \gamma}{}^{\delta}=\tilde{f}_{\alpha \gamma}{}^{\delta}\, \tilde{f}_{\lambda \beta}{}^{\gamma}- \tilde{f}_{\beta \gamma}{}^{\delta}\, \tilde{f}_{\lambda \alpha}{}^{\gamma}\,,
\end{equation}
and
\begin{equation}
    \label{jacobiH}
    f_{ab}{}^{c}\,f_{ec}{}^{d}=f_{ac}{}^{d}\,f_{eb}{}^{c}-f_{bc}{}^{d}\,f_{ea}{}^{c} \,.
\end{equation}
Given the above bases, one can expand the homomorphism $\partial$ into components, using its action on basis elements, as:
\begin{equation}
\label{partialbasis}
\partial\, t_a=\partial_{a}{}^{\alpha}\,\tau_{\alpha}\,.
\end{equation}
Similarly, one can expand the actions $\tilde{\rhd}\, : \mathfrak{g} \times \mathfrak{g} \to \mathfrak{g}$ and $\rhd \, : \mathfrak{g} \times \mathfrak{h} \to \mathfrak{h}$ into their respective components, as:
\begin{equation}
\label{tildetrbasis}
\tau_{\alpha}\, \tilde{\rhd}\, \tau_{\beta}=\tilde{\rhd}_{\alpha \beta}{}^{\gamma} \,\tau_{\gamma} \, ,
\end{equation}
and
\begin{equation}
\label{trbasis}
\tau_{\alpha} \rhd t_{a}=\rhd_{\alpha a}{}^{b}\,t_{b} \,.
\end{equation}

Once the above notation has been established, we proceed to rewrite the axioms of a differential crossed module in component form. We describe the detailed procedure on the example of the homomorphism axiom \eqref{0Axiom}, while the other axioms are treated in a similar fashion. Let $h=h^a\,t_a$ and $h'=h'^b\, t_b$ denote the expansion into a basis for the elements $h,h' \in \h$. Then, using the linearity of the Lie bracket and the homomorphism, the commutation relations \eqref{basis}, and the definition \eqref{partialbasis} of components of $\partial$, the left-hand side of \eqref{0Axiom} becomes:
\begin{equation}
\partial [h,h'] = \partial [h^a\,t_a, h'^b\,t_b]=h^a\,h'^b \,\partial [t_a,t_b]=h^a\, h'^b \,\partial (f_{ab}{}^{c} \,t_c)=h^a\, h'^b \, f_{ab}{}^{c} \partial_{c}{}^{\gamma} \tau_{\gamma}\,,
\end{equation}
Similarly, the right-hand side of \eqref{0Axiom} becomes:
\begin{equation}
[\partial h, \partial h'] = [\partial(h^a \, t_a), \partial (h'^b \, t_b)]=h^a\, h'^b [\partial_{a}{}^{\alpha} \, \tau_{\alpha}, \partial_{b}{}^{\beta}\, \tau_{\beta}]=h^a\, h'^b\, \partial_{a}{}^{\alpha}\, \partial_{b}{}^{\beta}\, [\tau_{\alpha}, \tau_{\beta}]=h^a\, h'^b\, \partial_{a}{}^{\alpha}\, \partial_{b}{}^{\beta}\, \tilde{f}_{\alpha \beta}{}^{\gamma} \tau_\gamma\,.
\end{equation}
Since this must hold for all $h,h'\in \mathfrak{h}$, or equivalently, for all $h^a$ and $h'^b$, and since the basis vectors $\tau_\gamma$ are linearly independent, the homomorphism axiom can be written in the component form as:
\begin{equation}
f_{ab}{}^{c}\,\partial_c{}^{\gamma}=\partial_a{}^{\alpha}\,\partial_b{}^{\beta}\,\tilde{f}_{\alpha \beta}{}^{\gamma}\,.
\end{equation}
Applying the above procedure to all axioms, we obtain:
\begin{enumerate}
\item Homomorphism:
\begin{equation}
\label{ax1}
f_{ab}{}^{c}\,\partial_c{}^{\gamma}=\tilde{f}_{\alpha \beta}{}^{\gamma}\, \partial_a{}^{\alpha}\,\partial_b{}^{\beta},
\end{equation}
\item Adjoint action:
\begin{equation}
\label{ax2}
\tilde{\rhd}_{\alpha \beta}{}^{\gamma}=\tilde{f}_{\alpha \beta}{}^{\gamma},
\end{equation}
\item $\mathfrak{h}$-distributivity:
\begin{equation}
\label{ax3}
f_{ab}{}^{c} \, \rhd_{\alpha c}{}^{d}= f_{ac}{}^{d} \, \rhd_{\alpha b}{}^{c}-f_{bc}{}^{d}\,\rhd_{\alpha a}{}^{c},
\end{equation}
\item $\mathfrak{g}$-distributivity:
\begin{equation}
\label{ax4}
\tilde{f}_{\alpha \beta}{}^{\gamma}\, \rhd_{\gamma a}{}^{c}=\rhd_{\alpha b}{}^{c}\,\rhd_{\beta a}{}^{b}-\rhd_{\beta b}{}^{c}\, \rhd_{\alpha a}{}^{b}
\end{equation}

\item $\mathfrak{g}$-equivariance:
\begin{equation}
\label{ax5}
\partial_{a}{}^{\beta}\, \tilde{f}_{\alpha \beta}{}^{\gamma}=\rhd_{\alpha a}{}^{b}\, \partial_{b}^{\gamma},
\end{equation}
\item Peiffer identity:
\begin{equation}
\label{ax6}
f_{ab}{}^{c}=\partial_{a}{}^{\alpha}\, \rhd_{\alpha b}{}^{c}.
\end{equation}
\end{enumerate}

At this point it is important to recall that the bases $\tau_\alpha$ and $t_a$, that we started from, are completely arbitrary. Therefore, we are free to perform any invertible transformations from these bases to any other. We exploit this freedom to transform into specially chosen bases, which in turn convert the components of the homomorphism $\partial$ into a matrix of pseudo-diagonal unit form, defined in detail below. This form of the homomorphism components will drastically simplify our axioms, and allow us to solve them completely.

As a first step, let us perform a transformation of bases with some matrices $M$ and $N$:
\begin{equation}
\label{transformbasish}
    t_{a} \quad \to \quad t_{a'}=M_{a'}{}^{b}\,t_{b} \,,
\end{equation}
\begin{equation}
\label{transformbasisg}
    \tau_{\alpha} \quad\to\quad \tau_{\alpha'}=N_{\alpha'}{}^{\beta}\, \tau_{\beta} \,.
\end{equation}
The only requirement for $M$ and $N$ is that they must be invertible, so that the new bases are bijectively related to the old bases. In particular, in the context of Lie algebras, there is no natural notion of a scalar product, so the matrices $M$ and $N$ need not respect any notion of unitarity or orthogonality. Thus far, the change of bases converts the components of $\partial$ according to the following rule:
\begin{equation}
    \partial_{a}{}^{\alpha} \Rightarrow \,  \partial_{a'}{}^{\alpha'}=M_{a'}{}^{b} \, \partial_{b}{}^{\beta}\, N_{\beta}{}^{\alpha'}.
\end{equation}

The next step is to construct matrices $M$ and $N$ so that the components of $\partial$ reduce to the pseudo-diagonal unit form, defined as follows:
\begin{equation}
\label{eq:pseudounitform}
[\partial]_{a}{}^{\alpha}=
\left(
\begin{array}{c|c}
I_{r \times r} & 0_{r \times (q-r)} \\
\hline
0_{(p-r) \times r} & 0_{(p-r) \times (q-r)}
\end{array}
\right)\,.
\end{equation}
Here we recognize that the matrix of components of $\partial$, which is of type $q\times p$, has been broken into blocks of types $r\times r$, $r \times (q-r)$, $(p-r)\times r$ and $(p-r)\times(q-r)$, the first of which is a unit matrix, while all others are zero matrices. Here $r$ denotes the rank of the homomorphism $\partial$. It is important to note that any rectangular matrix can be reduced to the above form using invertible matrices $M$ and $N$. The construction goes as follows. First, the matrix is reduced to its singular value decomposition form (see Appendix \ref{app:a} for a short review). After this step the matrix has the block form similar to the above, with its singular values $\sigma(i)$ ($i \in \{ 1,\dots, r \}$) on the diagonal of the $r\times r$ block.  The singular value decomposition method guarantees that all $\sigma(i) > 0$. Second, the singular value block is reduced to the unit matrix via an additional rescaling of the bases by the factors $1/\sqrt{\sigma(i)}$. Therefore, the combination of the singular value transformation and the rescaling transformation defines the matrices $M$ and $N$ which reduce any rectangular matrix of rank $r$ to the pseudo-diagonal unit form (\ref{eq:pseudounitform}).

After choosing the bases so that $\partial$ is in the form (\ref{eq:pseudounitform}), we proceed with the next step, by introducing the new notation for all indices, adapted to the block structure of $\partial$. Let us split all indices $a,b,c=1,2,\ldots, q$ into the form $a=(\ubar{a}, \bar{a})$ where $\ubar{a}=1,2,\ldots,r$ and $\bar{a}=r+1,r+2,\ldots,q$, and $\alpha, \beta, \gamma=1,2,\ldots, p$ into the form $\alpha=(\ubar{\alpha}, \bar{\alpha})$ where $\ubar{\alpha}=1,2,\ldots,r$ and $\bar{\alpha}=r+1,r+2,\ldots,p$. Note that, where it is possible, the corresponding underlined Latin and Greek indices can be interchanged for convenience, since they take values from the same interval. Using this splitting of the indices, one can see that the decomposition of the Lie algebras $\mathfrak{g}$ and $\mathfrak{h}$ as vector spaces, given by \eqref{decomposition}, corresponds to the spans over the underlined/overlined basis vectors, as follows:
\begin{equation} \label{eq:subspacesDef}
\mathfrak{o}_r = \operatorname{span}\{ t_{\ubar{a}} \}\,, \qquad
\ker \partial = \operatorname{span}\{ t_{\bar{a}} \}\,, \qquad
\operatorname{im} \partial = \operatorname{span}\{ \tau_{\ubar{\alpha}} \}\,, \qquad
\coker \partial = \operatorname{span}\{ \tau_{\bar{\alpha}} \}\,.
\end{equation}

The next step is to rewrite the statements of Theorem in component form. Using the decompositions described above, we obtain:
\begin{enumerate}
    \item $\operatorname{im}\partial$ is an ideal,
    \begin{equation} \label{eq:teoremaIdeal}
        \tilde{f}_{\ubar{\alpha} \beta}{}^{\bar{\gamma}}=0\,,
    \end{equation}
    \item $\ker \partial$ is an Abelian ideal,
    \begin{equation} \label{eq:teoremaAbelov}
        f_{\bar{a}b}{}^{c}=0\,,
    \end{equation}
    \item the restrictions of $\rhd$ given by \eqref{resT1} and \eqref{resT2} are trivial,
    \begin{equation} \label{eq:teoremaTrougao}
        \rhd_{\ubar{\alpha}\bar{a}}{}^{b}=0\,, \qquad \rhd_{\bar{\alpha}\bar{a}}{}^{\ubar{b}}=0\,.
    \end{equation}
\end{enumerate}
We now proceed to examine each of the axioms of the differential crossed module using the pseudo-diagonal unit form of the $\partial$, given by \eqref{eq:pseudounitform}, using the results of the Theorem, in order to solve each equation \eqref{ax1}-\eqref{ax6}, for every combination of free indices.

\subsection{Homomorphism}
The equation \eqref{ax1} describing the homomorphism property of $\partial$ written in basis dependent form has three free indices: $a=(\ubar{a}, \bar{a})$, $b=(\ubar{b}, \bar{b})$ and $\gamma=(\ubar{\gamma}, \bar{\gamma})$. This gives the total of eight combinations of these indices. Using the pseudo-diagonal unit form of $\partial$ given by \eqref{eq:pseudounitform} and the results of the Theorem, the only nontrivial combination of indices is $(\ubar{a},\ubar{b},\ubar{\gamma})$, giving:
\begin{equation}
\label{ax1bas}
f_{\ubar{a}\ubar{b}}{}^{\ubar{\gamma}} =\tilde{f}_{\ubar{a}\ubar{b}}{}^{\ubar{\gamma}} \,.
\end{equation}
Thus the homomorphism provides a relation between the subsets of structure constants of algebras $\mathfrak{g}$ and $\mathfrak{h}$. 

\subsection{Peiffer identity}
The Peiffer identity, given by \eqref{ax6}, can be split into symmetric and antisymmetric parts, given as:
\begin{equation}
    \frac{1}{2}(\partial_{a}{}^{\ubar{\alpha}}\, \rhd_{\ubar{\alpha}b}{}^{c}-\partial_{b}{}^{\ubar{\alpha}} \, \rhd_{\ubar{\alpha}a}{}^{c})=f_{ab}{}^{c}\,,
\qquad
    (\partial_{a}{}^{\ubar{\alpha}}\, \rhd_{\ubar{\alpha}b}{}^{c}+\partial_{b}{}^{\ubar{\alpha}} \, \rhd_{\ubar{\alpha}a}{}^{c})=0\,.
\end{equation}
The three free indices of these equations (namely $a$, $b$, and $c$) again give rise to the total of eight possible combinations. The nontrivial choice is $(\ubar{a},\ubar{b},c)$, giving
\begin{equation}
\label{ax6bas1}
    \rhd_{[\ubar{a}\ubar{b}]}{}^{c}= f_{\ubar{a}\ubar{b}}{}^{c}\,, \qquad
    \rhd_{(\ubar{a}\ubar{b})}{}^{c}= 0 \,.
\end{equation}
Combining the symmetric and antisymmetric pieces, we obtain:
\begin{equation}
\label{ax6bas3}
    \rhd_{\ubar{a}\ubar{b}}{}^{c}=f_{\ubar{a}\ubar{b}}{}^{c}\,.
\end{equation}
Equation \eqref{ax6bas3} expresses the components of $\rhd$ (for the given subset of indices) in terms of the structure constants of~$\mathfrak{h}$.

\subsection{$\mathfrak{g}$-equivariance}
The $\g$-equivariance axiom, given by \eqref{ax5}, again has three free indices, $\alpha$, $\gamma$ and $a$. The nontrivial choice is $(\alpha,\ubar{\gamma},\ubar{a})$, giving
\begin{equation}
\label{ax5bas2}
\rhd_{\alpha\ubar{a}}{}^{\ubar{b}}=\tilde{f}_{\alpha\ubar{a}}{}^{\ubar{b}}\,.
\end{equation}
Note that for $c=\ubar{c}$ in (\ref{ax6bas3}) and for $\alpha=\ubar{\alpha}$ in (\ref{ax5bas2}), the resulting equations overdetermine the components $\rhd_{\ubar{\alpha}\ubar{a}}{}^\ubar{b}$. However, because of the homomorphism property \eqref{ax1bas}, these equations are in fact identical. Therefore, equation \eqref{ax5bas2} expresses the components of $\rhd$ (for the given subset of indices) in terms of the structure constants of~$\mathfrak{g}$.

\subsection{$\mathfrak{h}$-distributivity}
The $\mathfrak{h}$-distributivity axiom, given by \eqref{ax3}, has four free indices: $a$, $b$, $d$ and $\alpha$. The following choices of these indices give nontrivial equations:
\begin{equation}
    \label{ax3bas1}
(\ubar{a},\ubar{b},d,\ubar{\alpha}):\qquad
    f_{\ubar{a}\ubar{b}}{}^{\ubar{c}}\, \rhd_{\ubar{\alpha}\ubar{c}}{}^{d}=f_{\ubar{a}\ubar{c}}{}^{d}\, \rhd_{\ubar{\alpha}\ubar{b}}{}^{\ubar{c}}-f_{\ubar{b}\ubar{c}}{}^{d}\, \rhd_{\ubar{\alpha}\ubar{a}}{}^{\ubar{c}}\,,
    \end{equation}
\begin{equation}
    \label{ax3bas2}
(\ubar{a},\ubar{b},\ubar{d},\bar{\alpha}):\qquad
    f_{\ubar{a}\ubar{b}}{}^{\ubar{c}}\, \rhd_{\bar{\alpha}\ubar{c}}{}^{\ubar{d}}=f_{\ubar{a}\ubar{c}}{}^{\ubar{d}}\, \rhd_{\bar{\alpha}\ubar{b}}{}^{\ubar{c}}-f_{\ubar{b}\ubar{c}}{}^{\ubar{d}}\, \rhd_{\bar{\alpha}\ubar{a}}{}^{\ubar{c}}\,,
    \end{equation}
\begin{equation}
    \label{ax3bas3}
(\ubar{a},\ubar{b},\bar{d},\bar{\alpha}):\qquad
    f_{\ubar{a}\ubar{b}}{}^{\ubar{c}}\, \rhd_{\bar{\alpha}\ubar{c}}{}^{\bar{d}}=f_{\ubar{a}\ubar{c}}{}^{\bar{d}}\, \rhd_{\bar{\alpha}\ubar{b}}{}^{\ubar{c}}-f_{\ubar{b}\ubar{c}}{}^{\bar{d}}\, \rhd_{\bar{\alpha}\ubar{a}}{}^{\ubar{c}}\,.
    \end{equation}
Note that the equation \eqref{ax3bas1} is in fact trivial. Namely, substituting \eqref{ax6bas3}, it reduces to the Jacobi identity (\ref{jacobiH}) for the algebra $\mathfrak{h}$. Similarly, equation \eqref{ax3bas2} is also trivial, since by substituting \eqref{ax1bas} and \eqref{ax5bas2} it reduces to the Jacobi identity (\ref{jacobiG}) for the algebra $\g$. However, equation \eqref{ax3bas3} is nontrivial, since after substituting \eqref{ax5bas2} it reduces to:
\begin{equation}
\label{ax3bas4}
    f_{\ubar{a}\ubar{b}}{}^{c}\,\rhd_{\bar{\alpha}c}{}^{\bar{d}}= f_{\ubar{a} \ubar{c}}{}^{\bar{d}}\,\tilde{f}_{\bar{\alpha}\ubar{b}}{}^{\ubar{c}}-f_{\ubar{b}\ubar{c}}{}^{\bar{d}}\,\tilde{f}_{\bar{\alpha}\ubar{a}}{}^{\ubar{c}}.
\end{equation}
This can be understood as a system of linear equations for components $\rhd_{\bar{\alpha}c}{}^{\bar{d}}$, to be solved in terms of structure constants of $\g$ and $\h$. It can be explicitly solved only once the structure constants have been specified, as we shall see in the example in Section \ref{secVI}. Also, note that the components $\rhd_{\bar{\alpha}c}{}^{\bar{d}}$ do not overlap with \eqref{ax6bas3} and \eqref{ax5bas2} for any choice of indices. 

\subsection{$\mathfrak{g}$-distributivity}

The $\mathfrak{g}$-distributivity axiom, given by \eqref{ax4}, has four free indices: $\alpha$, $\beta$, $a$ and $c$. The following choices of these indices give nontrivial equations:
    \begin{equation}
    \label{ax4bas1}
(\ubar{\alpha},\beta,\ubar{a},\ubar{c}):\qquad
    \tilde{f}_{\ubar{\alpha}\beta}{}^{\gamma}\, \rhd_{\gamma\ubar{a}}{}^{\ubar{c}}=\rhd_{\ubar{\alpha}b}{}^{\ubar{c}}\, \rhd_{\beta\ubar{a}}{}^{b}-\rhd_{\beta b}{}^{\ubar{c}}\, \rhd_{\ubar{\alpha}\ubar{a}}{}^{b}\,,
    \end{equation}
    \begin{equation}
    \label{ax4bas5}
(\bar{\alpha},\bar{\beta},\ubar{a},\ubar{c}):\qquad
    \tilde{f}_{\bar{\alpha}\bar{\beta}}{}^{\gamma}\, \rhd_{\gamma\ubar{a}}{}^{\ubar{c}}=\rhd_{\bar{\alpha} b}{}^{\ubar{c}}\, \rhd_{\bar{\beta}\ubar{a}}{}^{b}-\rhd_{\bar{\beta} b}{}^{\ubar{c}}\, \rhd_{\bar{\alpha}\ubar{a}}{}^{b}\,,
    \end{equation}
    \begin{equation}
      \label{ax4bas2}
(\ubar{\alpha},\ubar{\beta},\ubar{a},\bar{c}):\qquad
    \tilde{f}_{\ubar{\alpha}\ubar{\beta}}{}^{\gamma}\, \rhd_{\gamma\ubar{a}}{}^{\bar{c}}=\rhd_{\ubar{\alpha} b}{}^{\bar{c}}\, \rhd_{\ubar{\beta}\ubar{a}}{}^{b}-\rhd_{\ubar{\beta}b}{}^{\bar{c}}\, \rhd_{\ubar{\alpha}\ubar{a}}{}^{b}\,,
    \end{equation}
    \begin{equation}
    \label{ax4bas4}
(\ubar{\alpha},\bar{\beta},\ubar{a},\bar{c}):\qquad
    \tilde{f}_{\ubar{\alpha}\bar{\beta}}{}^{\ubar{\gamma}}\, \rhd_{\ubar{\gamma}\ubar{a}}{}^{\bar{c}}=\rhd_{\ubar{\alpha}\ubar{b}}{}^{\bar{c}}\, \rhd_{\bar{\beta}\ubar{a}}{}^{\ubar{b}}-\rhd_{\bar{\beta}b}{}^{\bar{c}}\, \rhd_{\ubar{\alpha}\ubar{a}}{}^{b}\,,
    \end{equation}
    \begin{equation}
    \label{ax4bas7}
(\bar{\alpha},\bar{\beta},\bar{a},\bar{c}):\qquad
    \tilde{f}_{\bar{\alpha}\bar{\beta}}{}^{\bar{\gamma}}\, \rhd_{\bar{\gamma}\bar{a}}{}^{\bar{c}}=\rhd_{\bar{\alpha}\bar{b}}{}^{\bar{c}}\, \rhd_{\bar{\beta}\bar{a}}{}^{\bar{b}}-\rhd_{\bar{\beta}\bar{b}}{}^{\bar{c}}\, \rhd_{\bar{\alpha}\bar{a}}{}^{\bar{b}}\,,
    \end{equation}
    \begin{equation}
    \label{ax4bas6}
(\bar{\alpha},\bar{\beta},\ubar{a},\bar{c}):\qquad
    \tilde{f}_{\bar{\alpha}\bar{\beta}}{}^{\gamma}\, \rhd_{\gamma\ubar{a}}{}^{\bar{c}}=\rhd_{\bar{\alpha}b}{}^{\bar{c}}\, \rhd_{\bar{\beta}\ubar{a}}{}^{b}-\rhd_{\bar{\beta}b}{}^{\bar{c}}\, \rhd_{\bar{\alpha}\ubar{a}}{}^{b}\,.
    \end{equation}
Note that \eqref{ax4bas1}, \eqref{ax4bas5}, \eqref{ax4bas2} and \eqref{ax4bas4} are trivial. Namely, substituting \eqref{ax5bas2} into \eqref{ax4bas1} and \eqref{ax4bas5}, they reduce to the Jacobi identity \eqref{jacobiG} for the algebra $\g$. Also, substituting \eqref{ax6bas3} into \eqref{ax4bas2}, it reduces to the Jacobi identity \eqref{jacobiH} for the algebra~$\mathfrak{h}$. Next, after substituting \eqref{ax6bas3} and \eqref{ax1bas} into \eqref{ax4bas4}, the latter reduces to:
\begin{equation}
    \rhd_{\bar{\beta}b}{}^{\bar{c}}\,f_{\ubar{\alpha}\ubar{a}}{}^{b}= f_{\ubar{\alpha} \ubar{b}}{}^{\bar{c}}\,\tilde{f}_{\bar{\beta}\ubar{a}}{}^{\ubar{b}}-\tilde{f}_{\ubar{\alpha}\bar{\beta}}{}^{\ubar{\gamma}}\,f_{\ubar{\gamma}\ubar{a}}{}^{\bar{c}}\,.
\end{equation}
After suitable renaming of indices, one can recognize that this is exactly the same relation as \eqref{ax3bas4}, already present and discussed in $\mathfrak{h}$-distributivity axiom.

The final two equations, \eqref{ax4bas7} and \eqref{ax4bas6}, are nontrivial and give rise to new equations for components of $\rhd$. The relation \eqref{ax4bas7} can be rewritten into a more compact form as
\begin{equation}
    \label{ax4bas9}
\tilde{f}_{\bar{\alpha}\bar{\beta}}{}^{\bar{\gamma}}\, \rhd_{\bar{\gamma}\bar{a}}{}^{\bar{c}}=2 \rhd_{[\bar{\alpha}\bar{b}}{}^{\bar{c}}\, \rhd_{\bar{\beta}]\bar{a}}{}^{\bar{b}}\,.
\end{equation}
It should be understood as a quadratic equation for the components $\rhd_{\bar{\gamma}\bar{a}}{}^{\bar{c}}$, to be solved in terms of the structure constants of $\g$. Finally, substituting \eqref{ax6bas3} and \eqref{ax5bas2} into \eqref{ax4bas6}, we obtain:
\begin{equation}
\label{ax4bas8}
\tilde{f}_{\bar{\alpha}\bar{\beta}}{}^{\ubar{\gamma}}\, f_{\ubar{\gamma}\ubar{a}}{}^{\bar{c}}+\tilde{f}_{\bar{\alpha}\bar{\beta}}{}^{\bar{\gamma}}\, \rhd_{\bar{\gamma}\ubar{a}}{}^{\bar{c}}=2 \rhd_{[\bar{\alpha}\ubar{b}}{}^{\bar{c}}\, \tilde{f}_{\bar{\beta}]\ubar{a}}{}^{\ubar{b}} +  2\,\rhd_{[\bar{\alpha}\bar{b}}{}^{\bar{c}}\, \rhd_{\bar{\beta}]\ubar{a}}{}^{\bar{b}}\,.
\end{equation}
Assuming that we have solved \eqref{ax4bas9} for the components $\rhd_{\bar{\gamma}\bar{a}}{}^{\bar{c}}$, equation \eqref{ax4bas8} can be understood as a system of linear equations for the components $\rhd_{\bar{\gamma}\ubar{a}}{}^{\bar{c}}$, to be combined with the similar system \eqref{ax3bas4} which depends on the same components of $\rhd$.

\subsection{\label{secIV-sum}Summary}

In order to summarize the results obtained in previous subsections, let us introduce the block-matrix notation for the structure constants and the action $\rhd$ as follows. Introduce the matrices $[f{}^{\ubar{c}}]_{ab}= f_{ab}{}^{\ubar{c}}$ and $[f{}^{\bar{c}}]_{ab}= f_{ab}{}^{\bar{c}}$, where indices $ab$ represent the rows and columns of the matrix $f{}^{\ubar{c}}$ (and similarly for the matrix $f{}^{\bar{c}}$), and write them in the block form, where the blocks correspond to the split $a = (\ubar{a},\bar{a})$:
\begin{equation}
\label{fmatrix}
[f{}^{\ubar{c}}]_{ab}=
\left(
\begin{array}{c|c}
f_{\ubar{a} \ubar{b}}{}^{\ubar{c}} & 0\\
\hline
0 & 0
\end{array}
\right), \quad 
[f{}^{\bar{c}}]_{ab}=
\left(
\begin{array}{c|c}
f_{\ubar{a} \ubar{b}}{}^{\bar{c}} & 0 \\
\hline
0  & 0
\end{array}
\right).
\end{equation}
Similarly, introduce $[\tilde{f}{}^{\ubar{\gamma}}]_{\alpha \beta}= \tilde{f}_{\alpha \beta}{}^{\ubar{\gamma}}$ and $[\tilde{f}{}^{\bar{\gamma}}]_{\alpha \beta}= \tilde{f}_{\alpha \beta}{}^{\bar{\gamma}}$,
\begin{equation}
\label{tildefmatrix}
[\tilde{f}{}^{\ubar{\gamma}}]_{\alpha \beta}=
\left(
\begin{array}{c|c}
\tilde{f}_{\ubar{\alpha} \ubar{\beta}}{}^{\ubar{\gamma}} & \tilde{f}_{\ubar{\alpha} \bar{\beta}}{}^{\ubar{\gamma}}\\
\hline
\tilde{f}_{\bar{\alpha} \ubar{\beta}}{}^{\ubar{\gamma}}  & \tilde{f}_{\bar{\alpha} \bar{\beta}}{}^{\ubar{\gamma}}
\end{array}
\right), \quad 
[\tilde{f}{}^{\bar{\gamma}}]_{\alpha \beta}=
\left(
\begin{array}{c|c}
0 & 0 \\
\hline
0  & \tilde{f}_{\bar{\alpha} \bar{\beta}}{}^{\bar{\gamma}}
\end{array}
\right),
\end{equation}
as well as $[\rhd_{\ubar{\alpha}}]_{ab}=\rhd_{\ubar{\alpha}a}{}^{b}$ and $[\rhd_{\bar{\alpha}}]_{ab}=\rhd_{\bar{\alpha}a}{}^{b}$:
\begin{equation}
\label{rhdmatrix}
[\rhd_{\ubar{\alpha}}]_{ab}=
\left(
\begin{array}{c|c}
\rhd_{\ubar{\alpha}\ubar{a}}{}^{\ubar{b}} & \rhd_{\ubar{\alpha}\ubar{a}}{}^{\bar{b}}\\
\hline
0 & 0
\end{array}
\right), \quad 
[\rhd_{\bar{\alpha}}]_{ab}=
\left(
\begin{array}{c|c}
\rhd_{\bar{\alpha}\ubar{a}}{}^{\ubar{b}} & \rhd_{\bar{\alpha}\ubar{a}}{}^{\bar{b}} \\
\hline
0  & \rhd_{\bar{\alpha}\bar{a}}{}^{\bar{b}}
\end{array}
\right).
\end{equation}
Note that certain blocks of the above matrices are zero, as a consequence of the Theorem (see equations (\ref{eq:teoremaIdeal}), (\ref{eq:teoremaAbelov}) and (\ref{eq:teoremaTrougao})). In addition, the axioms introduce restrictions on the nonzero blocks, as follows:
\begin{itemize}
\item Homomorphism gives the relation (\ref{ax1bas}),
\begin{equation} \label{ax1basponovo}
f_{\ubar{a}\ubar{b}}{}^{\ubar{\gamma}} =\tilde{f}_{\ubar{a}\ubar{b}}{}^{\ubar{\gamma}} \,,
\end{equation}
which relates the corresponding blocks of the structure constants matrices.
\item Peiffer identity gives the relation (\ref{ax6bas3}),
\begin{equation} \label{ax6bas3ponovo}
\rhd_{\ubar{a}\ubar{b}}{}^{c}=f_{\ubar{a}\ubar{b}}{}^{c}\,,
\end{equation}
which determines the appropriate blocks of the matrix for action $\rhd$ in terms of the structure constants.
\item $\g$-equivariance gives the relation (\ref{ax5bas2}),
\begin{equation}  \label{ax5bas2ponovo}
\rhd_{\alpha\ubar{a}}{}^{\ubar{b}}=\tilde{f}_{\alpha\ubar{a}}{}^{\ubar{b}}\,,
\end{equation}
which also determines the appropriate blocks of the matrix for action $\rhd$ in terms of the structure constants.
\item $\h$-distributivity gives the relation (\ref{ax3bas4}),
\begin{equation} \label{ax3bas4ponovo}
f_{\ubar{a}\ubar{b}}{}^{c}\,\rhd_{\bar{\alpha}c}{}^{\bar{d}}= f_{\ubar{a} \ubar{c}}{}^{\bar{d}}\,\tilde{f}_{\bar{\alpha}\ubar{b}}{}^{\ubar{c}}-f_{\ubar{b}\ubar{c}}{}^{\bar{d}}\,\tilde{f}_{\bar{\alpha}\ubar{a}}{}^{\ubar{c}}\,,
\end{equation}
which represents a system of linear equations for the appropriate blocks of the matrix for action $\rhd$.
\item $\g$-distributivity gives the relations (\ref{ax4bas9}) and (\ref{ax4bas8}),
\begin{equation} \label{ax4bas9ponovo}
\tilde{f}_{\bar{\alpha}\bar{\beta}}{}^{\bar{\gamma}}\, \rhd_{\bar{\gamma}\bar{a}}{}^{\bar{c}}=2 \rhd_{[\bar{\alpha}\bar{b}}{}^{\bar{c}}\, \rhd_{\bar{\beta}]\bar{a}}{}^{\bar{b}}\,,
\end{equation}
and
\begin{equation} \label{ax4bas8ponovo}
\tilde{f}_{\bar{\alpha}\bar{\beta}}{}^{\ubar{\gamma}}\, f_{\ubar{\gamma}\ubar{a}}{}^{\bar{c}}+\tilde{f}_{\bar{\alpha}\bar{\beta}}{}^{\bar{\gamma}}\, \rhd_{\bar{\gamma}\ubar{a}}{}^{\bar{c}}=2 \rhd_{[\bar{\alpha}\ubar{b}}{}^{\bar{c}}\, \tilde{f}_{\bar{\beta}]\ubar{a}}{}^{\ubar{b}} +  2\,\rhd_{[\bar{\alpha}\bar{b}}{}^{\bar{c}}\, \rhd_{\bar{\beta}]\ubar{a}}{}^{\bar{b}}\,,
\end{equation}
which also represent a system of equations for the appropriate blocks of the matrix for action $\rhd$.
\end{itemize}

Given the above equations, the algorithm for the construction of the differential crossed module proceeds as follows. First, note that the homomorphism provides a relation between the structure constants of the algebras $\g$ and $\h$, so they need to be a priori chosen to satisfy this condition, as well as the conditions of the Theorem. Once this has been established, the remaining axioms represent a system of equations for various blocks of the action $\rhd$. In order to solve this system, we first rewrite (\ref{ax4bas9ponovo}) in the form
\begin{equation}
\label{reprhd}
[Y_{\bar{\alpha}}, Y_{\bar{\beta}}]=\tilde{f}_{\bar{\alpha}\bar{\beta}}{}^{\bar{\gamma}}\, Y_{\bar{\gamma}},
\end{equation}
where $[Y_{\bar{\alpha}}]_{\bar{a}\bar{b}}=\,\rhd_{\bar{\alpha}\bar{a}}{}^{\bar{b}}$ denotes the corresponding block of the action $\rhd$. This equation states that $Y_{\bar{\alpha}}$ must be a representation of $\coker \partial$, which despite not being a subalgebra of $\g$, is an algebra in its own right, with generators $\tau_{\bar{\alpha}}$ spanned over the barred Greek indices, and with structure constants given by (\ref{reprhd}). The representation $Y_{\bar{\alpha}}$ lives in the subspace $\ker \partial$, spanned over the vectors $t_{\bar{a}}$. Put differently, $\ker\partial$ must admit a matrix representation of $\coker\partial$ with the dimension $q-r$. If such a representation exists, then it is a solution to \eqref{reprhd}. Trivial representation is always a solution to this equation, so it always has a nonempty set of solutions.

After solving \eqref{reprhd}, the remaining equations \eqref{ax3bas4ponovo} and \eqref{ax4bas8ponovo} become a system of linear equations for the appropriate block of the action $\rhd$.
Denoting this block as $\rhd_{\bar{\alpha}\ubar{c}}{}^{\bar{d}}=X_{\bar{\alpha}\ubar{c}}{}^{\bar{d}}$, the two equations can be rewritten as
\begin{equation}
\label{linearhdis}
f_{\ubar{a}\ubar{b}}{}^{\ubar{c}}\,X_{\bar{\alpha}\ubar{c}}{}^{\bar{d}}= f_{\ubar{a} \ubar{c}}{}^{\bar{d}}\,\tilde{f}_{\bar{\alpha}\ubar{b}}{}^{\ubar{c}}-f_{\ubar{b}\ubar{c}}{}^{\bar{d}}\,\tilde{f}_{\bar{\alpha}\ubar{a}}{}^{\ubar{c}}- f_{\ubar{a}\ubar{b}}{}^{\bar{c}}Y_{\bar{\alpha}\bar{c}}{}^{\bar{d}},
\end{equation}
and 
\begin{equation}
\label{lineargdis}
\tilde{f}_{\bar{\alpha}\bar{\beta}}{}^{\bar{\gamma}}\,X_{\bar{\gamma}\ubar{a}}{}^{\bar{c}}-Y_{\bar{\alpha}\bar{b}}{}^{\bar{c}}\,X_{\bar{\beta}\ubar{a}}{}^{\bar{b}}+Y_{\bar{\beta}\bar{b}}{}^{\bar{c}}\,X_{\bar{\alpha}\ubar{a}}{}^{\bar{b}}=-\tilde{f}_{\bar{\alpha}\bar{\beta}}{}^{\ubar{\gamma}}\,f_{\ubar{\gamma}\ubar{a}}+Y_{\bar{\alpha}\bar{b}}{}^{\bar{c}}\,\tilde{f}_{\bar{\beta}\ubar{a}}{}^{\bar{b}}-Y_{\bar{\beta}\bar{b}}{}^{\bar{c}}\,\tilde{f}_{\bar{\alpha}\ubar{a}}{}^{\bar{b}}\,.
\end{equation}
These two equations can be further cast into the generic form $A_1x=b_1$ and $A_2x=b_2$, if one defines a vector of the unknowns
\begin{equation}
\label{vectorization}
[x]_{(\bar{\alpha},\ubar{a},\bar{c})}=X_{\bar{\alpha}\ubar{a}}{}^{\bar{c}}\,.
\end{equation}
Here we are using the multi-index notation, where the multi-index $(\bar{\alpha},\ubar{a},\bar{c})$ takes values from $1$ to $N=(p-r)r(q-r)$. The matrices $A_1$ and $A_2$ then take the form
\begin{equation}
[A_1]_{(\bar{\alpha},\bar{d},\ubar{a},\ubar{b}),(\bar{\mu},\ubar{c},\bar{e})}=\delta_{\bar{\alpha}}^{\bar{\mu}}\,\delta_{\bar{d}}^{\bar{e}}\,f_{\ubar{a}\ubar{b}}{}^{\bar{c}}\,,
\end{equation}  
\begin{equation}
[A_2]_{(\bar{\alpha},\bar{\beta},\ubar{a},\bar{c}),(\bar{\mu},\ubar{\nu},\bar{e})}=\delta_{\ubar{a}}^{\bar{\nu}}\,\delta_{\bar{c}}^{\bar{e}}\,\tilde{f}_{\bar{\alpha}\bar{\beta}}{}^{\bar{\mu}}-\delta_{\bar{\mu}}^{\bar{\beta}}\,\delta_{\ubar{\nu}}^{\ubar{a}}\,Y_{\bar{\alpha}\bar{e}}{}^{\bar{c}}+\,\delta_{\bar{\mu}}^{\bar{\alpha}}\,\delta_{\ubar{\nu}}^{\ubar{a}}\,Y_{\bar{\beta}\bar{e}}{}^{\bar{c}}\,,
\end{equation}
while the column-vectors $b_1$ and $b_2$ take the form
\begin{equation}
[b_1]_{(\bar{\alpha},\bar{d},\ubar{a},\ubar{b})}= f_{\ubar{a} \ubar{c}}{}^{\bar{d}}\,\tilde{f}_{\bar{\alpha}\ubar{b}}{}^{\ubar{c}}-f_{\ubar{b}\ubar{c}}{}^{\bar{d}}\,\tilde{f}_{\bar{\alpha}\ubar{a}}{}^{\ubar{c}}- f_{\ubar{a}\ubar{b}}{}^{\bar{c}}Y_{\bar{\alpha}\bar{c}}{}^{\bar{d}}\,,
\end{equation}
\begin{equation}
[b_2]_{(\bar{\alpha},\bar{\beta},\ubar{a},\bar{c})}=-\tilde{f}_{\bar{\alpha}\bar{\beta}}{}^{\ubar{\gamma}}\,f_{\ubar{\gamma}\ubar{a}}{}^{\bar{c}}+Y_{\bar{\alpha}\bar{b}}{}^{\bar{c}}\,\tilde{f}_{\bar{\beta}\ubar{a}}{}^{\bar{b}}-Y_{\bar{\beta}\bar{b}}{}^{\bar{c}}\,\tilde{f}_{\bar{\alpha}\ubar{a}}{}^{\bar{b}}\,.
\end{equation}

Now we turn our attention to solving this system of equations and finding conditions when it is solvable. To that end, note that the matrices $A_1$ and $A_2$ are rectangular in general, so the most convenient method to study the system of equations is the Moore-Penrose method, described in Appendix \ref{app:a}. It provides a general solution to any matrix equation, in particular to \eqref{ax3bas4ponovo}, together with the condition when the solution exists. In our case, this condition is
\begin{equation}
\label{condition1}
(\one -A_1\,A_1^{\sharp})b_1=0\,,
\end{equation}
where $A_1^{\sharp}$ denotes the Moore-Penrose inverse of the matrix $A_1$. This condition may give additional restrictions on $f$, $\tilde{f}$ and $Y$. According to the Moore-Penrose method, if the above condition is satisfied, the general solution for the equation $A_1 x = b_1$ is given by
\begin{equation}
\label{solution1}
x=x_0+P_1z\,,
\end{equation}
where
\begin{equation} \label{DefX0P1}
x_0 = A_1^{\sharp}b_1 \,, \qquad P_1 = \one -A_1A_1^{\sharp}\,.
\end{equation}
Note that $x_0$ is the so-called minimum-norm solution, $P_1$ is a projector onto the null space of $A_1$, and $z$ is an arbitrary vector.

Once we have obtained the solution for the first system, we can substitute it into the matrix equation corresponding to \eqref{ax4bas8ponovo}, i.e., the system $A_2 x = b_2$, to obtain
\begin{equation}
\label{matrixgdis2}
A_2\,P_1z=b_2-A_2\,x_0\,,
\end{equation}
which is now a matrix equation for $z$. The Moore-Penrose condition for this equation to have a solution is:

\begin{equation}
\label{condition2}
(\one -A_2P_1(A_2P_1)^{\sharp})(b_2-A_2\,x_0)=0\,.
\end{equation}
If this second condition is also satisfied, the solution for $z$ is given by
\begin{equation} \label{solution2}
z = z_0 + P_2 w\,,
\end{equation}
where we now have
\begin{equation} \label{DefZ0P2}
z_0 = (A_2 P_1)^\sharp (b_2-A_2x_0)\,, \qquad P_2 = \one  - A_2 P_1 (A_2 P_1)^\sharp\,,
\end{equation}
and $w$ is an arbitrary vector. Substituting (\ref{solution2}) into (\ref{solution1}), we finally obtain the complete solution of both systems,
\begin{equation}
x = x_0 + P_1z_0 + P_1 P_2 w\,,
\end{equation}
where $x_0$, $z_0$, $P_1$ and $P_2$ are explicitly given in (\ref{DefX0P1}) and (\ref{DefZ0P2}). This completes the algorithm for the construction of a differential crossed module.

In conclusion, although certain components of structure constants for $\g$ and $\h$ initially do not seem to be constrained, not every choice of these algebras will yield a differential crossed module, since these components are constrained by conditions \eqref{condition1} and \eqref{condition2}. Only when both of these conditions are satisfied, there exists a solution to \eqref{ax3bas4ponovo} and \eqref{ax4bas8ponovo}. In other words, only then $\g$ and $\h$ are mutually compatible and can form a differential crossed module. The Moore-Penrose method then provides a way to calculate the remaining block $\rhd_{\bar{\alpha}\ubar{c}}{}^{\bar{d}}$ of the matrix for the action $\rhd$. Note that the conditions \eqref{condition1} and \eqref{condition2} are highly nonlinear, and can be tested only numerically for a generic choice of $\g$ and $\h$. In some special cases one can study them analytically, and some of these cases are presented in the next section.

\section{\label{secV}Classification of differential crossed modules}

In this section, we provide one way of classifying differential crossed modules. From the point of view of mathematics, this is useful for gaining a better general understanding of crossed modules, while from the physics point of view, it is useful for understanding their physical interpretation in the context of the corresponding $2BF$ theory. Using the results from the previous section, we perform the classification based on the rank of the homomorphism $\partial$, discussing the cases $r=0$, $r=1$, and $r\geqslant 2$, the latter being of most interest. We assume that algebras $\g$ and $\h$ are specified, that the Theorem is satisfied, as well as the conditions (\ref{ax1bas}), (\ref{condition1}) and (\ref{condition2}). In the case $r\geqslant 2$, we perform further classification based on the properties of $\g$ and $\h$. In all of the cases, we rely on the detailed results of the Subsection~\ref{secIV-sum}.

\subsection{Case $r=0$}

Let us examine the differential crossed modules where $\partial$ has rank $r=0$. These crossed modules are referred to as \emph{trivial} since the homomorphism $\partial$ is trivial, in the sense that all of its singular values are zero. According to the Theorem, Lie algebra $\mathfrak{h}$ must be Abelian. The action $\rhd$ now only has the $\rhd_{\bar{\alpha}\bar{a}}{}^{\bar{b}}$ nonzero block, which only has to satisfy \eqref{ax4bas9}, meaning $\rhd_{\bar{\alpha}}$ is just some representation of $\g$ on $q$-dimensional vector space $\h$. In the literature, numerous examples of such crossed modules are known, as stated in Subsection \ref{secIIb}.

\subsection{Case $r=1$}

When $r=1$, we have that $\operatorname{im}\partial$ and $\mathfrak{o}$ are $1$-dimensional, which in turn implies that again $\h$ must be Abelian. Based on the results of the previous section, the restriction $\rhd : \operatorname{im}\partial \times \h \to \h$ is trivial. Components of the restriction $\rhd:\, \operatorname{coker}\partial \times \mathfrak{o} \to \mathfrak{0}$ can be calculated directly, using \eqref{ax5bas2}. Furthermore \eqref{ax3bas4} becomes trivial and imposes no conditions. Components $(Y_{\bar{\alpha}})_{\bar{a}\bar{b}}=\,\rhd_{\bar{\alpha}\bar{a}}{}^{\bar{b}}$ can still be chosen so that they represent $(q-1)$-dimensional matrix representation of elements in $\operatorname{coker}\partial$. Components $X_{\bar{\alpha}}$ can be calculated from \eqref{ax4bas8}, with only one condition for the existence of solutions, namely
\begin{equation}
    (\one -A_2\,A_2^{\sharp})b_2=0\,.
\end{equation}
This condition can always be satisfied by setting $Y_{\bar{\alpha}}=0$, in other words choosing a trivial representation. For other representations, it is necessary to verify that above condition is satisfied. The algebra $\g$ can be arbitrarily chosen, and crossed module can always be constructed. Further classification can be carried out based on the choice of representation $Y_{\bar{\alpha}}$.

\subsection{Case $r\geqslant 2$}

For a generic choice of $\g$ and $\h$, this case can only be studied using the detailed analysis described in Subsection \ref{secIV-sum}. Nevertheless, for some specific choices of either $\g$ or $\h$, one can say more, which allows us to perform further classification, based on the properties of the two Lie algebras.

\subsubsection{$\mathfrak{h}$ is Abelian}

If $\mathfrak{h}$ is Abelian, this implies that $\mathfrak{o}_r$ is also Abelian, and so is the ideal $\operatorname{im}\partial$ of the algebra $\mathfrak{g}$, as a consequence of the homomorphism property. A further consequence of this is that algebra $\mathfrak{g}$ cannot be simple nor semi-simple. As a result of \eqref{ax6bas3}, the restriction $\rhd:\, \operatorname{im}\partial\times\h\to \h$ must be trivial. Then equation \eqref{ax3bas4} becomes trivial, and one can always construct this type of differential crossed module, since \eqref{ax4bas8} becomes homogeneous, and trivial choice for $Y_{\bar{\alpha}}$ is always a solution of \eqref{ax4bas9}. Nontrivial solution to $Y_{\bar{\alpha}}$ is possible if $\ker\partial$ admits a matrix representation of $\operatorname{coker}\partial$. 

\subsubsection{$\mathfrak{g}$ is Abelian}

If $\mathfrak{g}$ is Abelian, this implies that its ideal $\operatorname{im}\partial$ is also Abelian. This further implies that the whole algebra $\mathfrak{h}$ must be Abelian. We are free to choose the dimensions of $\mathfrak{g}$ and $\ker\partial$.

\subsubsection{$\mathfrak{h}$ is simple or semisimple}

When $\h$ is simple or semisimple, its Abelian ideal must be trivial, which implies $q=r$. The algebra $\h$ is exactly embedded in $\g$ as simple or semisimple ideal. Furthermore, this implies that \eqref{ax4bas9}, \eqref{ax4bas8} and \eqref{ax3bas4} vanish completely. The action $\rhd$ is fixed and exactly identical to the Lie bracket of $\mathfrak{g}$ acting on its ideal.

\subsubsection{$\mathfrak{g}$ is simple}

When $\g$ is simple, then $\g$ has no nontrivial ideals. The only allowed ideals are $\{0\}$ and $\g$ itself. The former corresponds to the case $r=0$, while in the latter case, $\coker\partial$ is trivial, and \eqref{ax4bas9}, \eqref{ax4bas8} and \eqref{ax3bas4} vanish identically. This means that the components of $\rhd$ are uniquely determined. Algebra $\h$ must only contain a subspace isomorphic to~$\g$.

\subsubsection{$\mathfrak{g}$ is semi-simple}

When $\g$ is semi-simple and $\operatorname{im}\partial$ is an ideal in $\g$, based on the Structure Theorem for semisimple Lie algebras \cite{Serre2001, FultonHarris1991}, it has a unique and complimentary ideal. This means that $\g$ is now direct sum of ideals, therefore the blocks $\tilde{f}_{\bar{\alpha}\ubar{\beta}}{}^{\ubar{\gamma}}$ and $\tilde{f}_{\ubar{\alpha}\bar{\beta}}{}^{\bar{\gamma}}$ are zero. Equation \eqref{ax4bas8} vanishes and we are left with \eqref{ax4bas9} and \eqref{ax3bas4}. The latter now takes the form:
\begin{equation}
    f_{\ubar{a}\bar{b}}{}^{\bar{c}}\,\rhd_{\bar{\alpha}\bar{c}}{}^{\bar{d}}-f_{\ubar{a}\bar{c}}{}^{\bar{d}}\,\rhd_{\bar{\alpha}\bar{b}}{}^{\bar{c}}=0\,.
\end{equation}
So the problem of determining the components of $\rhd$ reduces to finding a representation of $\operatorname{coker}\partial$ on vector space of $\ker \partial$ that satisfies this condition. The trivial representation of $\coker\partial$ always satisfies it.

\subsubsection{The dimension of $\g$ or $\h$ equals $r$}

In both of these cases, a differential crossed module can always be constructed. Equations \eqref{ax3bas4}, \eqref{ax4bas9} and \eqref{ax4bas8} vanish identically. Differential crossed module consists of the algebra $\h$ which is a direct sum (as a vector space) of an Abelian ideal of dimension $p-r$ and a complement of dimension $r$. The complement is isomorphic to the ideal of the algebra $\g$, which is a direct sum of this ideal and $\coker\partial$. The action $\rhd$ is uniquely determined by this.

\section{\label{secVI}Construction of an example}

In this section, we will present in detail a novel example of a nontrivial differential crossed module. This will illustrate the procedure for the construction discussed in Subsection \ref{secIV-sum}.

We begin by specifying the algebras $\g$ and $\h$. Let $\g=\mathfrak{b_2}$ be the so-called \emph{Borel subalgebra of} $\mathfrak{gl}(2)$. This is the Lie algebra of the upper-triangular $2\times2$ matrices, having the dimension $p=3$. Its standard basis, denoted as $\tau_\alpha=\{x,y,z\}$, is given as:
\begin{equation}
\label{basisGmat}
x=
\begin{pmatrix}
0 & 1 \\
0 & 0
\end{pmatrix}\,,
\qquad
y=
\begin{pmatrix}
-1 & 0 \\
0 & 0
\end{pmatrix}\,,
\qquad
z=
\begin{pmatrix}
0 & 0 \\
0 & 1
\end{pmatrix} \,.
\end{equation}
The commutation relations are:
\begin{equation}
    \label{comrelG}
    [x,y]=x \,, \qquad [x,z]=x \,, \qquad [y,z]=0 \,.
\end{equation}
Here, the affine algebra $\mathfrak{aff}(1)= \sspan\{x,y\}$ is an ideal in $\g$. The matrix form of the structure constants in this basis is given as:
\begin{equation}
\label{SCg}
\tilde{f}_{\alpha \beta}{}^{1}=\begin{pmatrix}
0 & 1 & 1 \\
-1 & 0 & 0 \\
-1 & 0 & 0
\end{pmatrix} \,, \qquad \tilde{f}_{\alpha \beta}{}^{2}=\tilde{f}_{\alpha \beta}{}^{3}= \begin{pmatrix}
0 & 0 & 0 \\
0 & 0 & 0 \\
0 & 0 & 0
\end{pmatrix}
\,.
\end{equation}

Next, let $\h$ be the so-called \emph{extended affine algebra}, whose standard basis is denoted as $t_a=\{f_1,f_2,e_1,e_2\}$. It has dimension $q=4$, and the only nonzero commutation relation is
\begin{equation}
\label{comrelH}
[f_1,f_2]=f_1+e_1 \,,
\end{equation}
giving us the matrix form of structure constants as follows:
\begin{equation}
    \label{SCh}
f_{ab}{}^{1}=f_{ab}{}^{3}=
\begin{pmatrix}
0 & 1 & 0 & 0 \\
-1 & 0 & 0 & 0 \\
0 & 0 & 0 & 0 \\
0 & 0 & 0 & 0
\end{pmatrix}\,,
\qquad
f_{ab}{}^{2}=f_{ab}{}^{4}=\begin{pmatrix}
0 & 0 & 0 & 0 \\
0 & 0 & 0 & 0 \\
0 & 0 & 0 & 0 \\
0 & 0 & 0 & 0
\end{pmatrix} \,.
\end{equation}
It is called ``extended affine'' because $\sspan\{e_1,e_2\}$ forms an Abelian ideal, extending $\sspan\{ f_1,f_2 \}$, which would otherwise be precisely $\mathfrak{aff}(1)$. In other words, $\mathfrak{aff}(1)$ is the quotient algebra $\h / \sspan\{e_1,e_2\} $.

We should emphasize that the choices of $\g$ and $\h$ satisfy the conditions provided by the Theorem, precisely because $\h$ represents an extension of the \emph{same} affine algebra which is an ideal in $\g$. This property allows us to introduce the homomorphism $\partial$ between these two algebras, such that it maps $\sspan\{f_1,f_2\}$ to $\sspan\{x,y\}$ as an isomorphism. This implies that the rank of $\partial$ is $r=2$, and fixes the general matrix form of $\partial$ as
\begin{equation}
    \label{partialGen}
\partial=
\begin{pmatrix}
a & b & 0\\
c & d & 0\\
0 & 0 & 0\\
0 & 0 & 0  
\end{pmatrix}\,,
\end{equation}
where $a,b,c,d \in \mathbb{R}$ are arbitrary coefficients, satisfying only the condition that $ad-bc\neq0$, since $\partial$ must have rank $r=2$. Therefore, in the context of the notation introduced by equation (\ref{eq:subspacesDef}), we can make the following identifications:
\begin{equation}
\mathfrak{o}_r = \operatorname{span}\{ f_1,f_2 \}\,, \qquad
\ker \partial = \operatorname{span}\{ e_1,e_2 \}\,, \qquad
\operatorname{im} \partial = \mathfrak{aff}(1) = \operatorname{span}\{ x,y \}\,, \qquad
\coker \partial = \operatorname{span}\{ z \}\,.
\end{equation}

The next step is to introduce a change of bases in algebras $\g$ and $\h$, such that we tranform the homomorphism $\partial$ into the pseudo-diagonal unit form \eqref{eq:pseudounitform}, denoted by $\Sigma$. In order to do this, first note that, as described at the beginning of Section \ref{secIV}, the pseudo-diagonal unit form is obtained by performing the singular value decomposition, followed by a rescaling using the singular values. Explicit form of these transformations can be written as
\begin{equation}
    \label{decompositionPartial}
    \partial=U\,D_1 \Sigma \, D_2\,V^T\,,
\end{equation}
where we have chosen
\begin{equation}
U=
\begin{pmatrix}
    \cos\psi & -\sin\psi& 0& 0\\
    \sin\psi & \cos\psi& 0& 0\\
    0 & 0 & 1 & 0\\
    0 &0 & 0 & 1
\end{pmatrix}\,, \qquad 
V^T=
\begin{pmatrix}
    \cos\theta & \sin\theta& 0\\
    -\sin\theta & \cos\theta& 0\\
    0 & 0 & 1 
\end{pmatrix}\,,
\end{equation}
and $D_1=\diag(\sqrt{\sigma_1}, \sqrt{\sigma_2},1,1)$ and $D_2=\diag(\sqrt{\sigma_1}, \sqrt{\sigma_2},1)$, where $\sigma_1, \sigma_2$ are nonzero singular values of $\partial$. This enables us to reparametrize $\partial$ by passing from parameters $a,b,c,d$ to new parameters $\psi, \theta, \sigma_1, \sigma_2$, introduced in the above matrices. In the new parametrization, the matrix of $\partial$ takes the following form:
\begin{equation} \label{eq:PartialMatrixForm}
\partial=
\begin{pmatrix}
\sigma_1\cos\psi\cos\theta+ \sigma_2\sin\psi \sin\theta & \sigma_1\cos\psi\sin\theta-\sigma_2\sin\psi\cos\theta & 0\\
\sigma_1\sin\psi\cos\theta-\sigma_2\cos\psi\sin\theta& \sigma_1\sin\psi\sin\theta+\sigma_2\cos\psi\cos\theta & 0\\
0 & 0 & 0\\
0 & 0 & 0 
\end{pmatrix}\,.
\end{equation}
Then, the inverse of (\ref{decompositionPartial}) becomes
\begin{equation} \label{decompositionPartialInverse}
 \left( D_1^{-1} U^T \right) \partial \left( V D_2^{-1} \right) = \Sigma \,.
\end{equation}
From the form of (\ref{decompositionPartialInverse}), we obtain the matrices for the transformations of bases in $\g$ and $\h$. The basis of $\g$ is transformed with matrix $D_2V^T$, while the basis of $\h$ is transformed with $D_1^{-1}U^T$. We thus obtain the following new bases. For algebra $\g$ we have
\begin{equation}
  \tau_\alpha'=\left\{\sqrt{\sigma_1} \cos\theta \,x +\sqrt{\sigma_1} \sin\theta \, y\,, -\sqrt{\sigma_2} \sin\theta\,x + \sqrt{\sigma_2} \cos\theta\, y\,, z\right\}\,,
\end{equation}
while for algebra $\h$ we have
\begin{equation}
t_a'=\left\{\frac{\cos\psi}{\sqrt{\sigma_1}}f_1+ \frac{\sin\psi}{\sqrt{\sigma_1}}f_2, \frac{-\sin\psi}{\sqrt{\sigma_2}}f_1+ \frac{\cos\psi}{\sqrt{\sigma_2}}f_2, e_1,e_2\right\}\,.
\end{equation}
In the new bases, the structure constants of $\g$ take the form
\begin{align}
\tilde f'_{\alpha\beta}{}^1 = \sqrt{\sigma_2} \cos\theta
\begin{pmatrix}
0 & 1 &\ds \frac{\cos\theta}{\sqrt{\sigma_2}} \\
-1 & 0 &\ds - \frac{\sin\theta}{\sqrt{\sigma_1}} \\
\ds- \frac{\cos\theta}{\sqrt{\sigma_2}} &
\ds \frac{\sin\theta}{\sqrt{\sigma_1}} & 0
\end{pmatrix}\,, \quad
\tilde f'_{\alpha\beta}{}^2 = -\sqrt{\sigma_1} \sin\theta
\begin{pmatrix}
0 & 1 &\ds \frac{\cos\theta}{\sqrt{\sigma_2}} \\
-1 & 0 &\ds - \frac{\sin\theta}{\sqrt{\sigma_1}} \\
\ds- \frac{\cos\theta}{\sqrt{\sigma_2}} &
\ds \frac{\sin\theta}{\sqrt{\sigma_1}} & 0
\end{pmatrix}\,, \quad
\tilde f'_{\alpha\beta}{}^3 = \begin{pmatrix}
0 & 0 & 0 \\
0 & 0 & 0 \\
0 & 0 & 0
\end{pmatrix}\,,
\end{align}
while the structure constants of $\h$ become
\begin{equation}
\begin{array}{rcr}
\label{newSCh}
f'_{ab}{}^1 =\dfrac{\cos\psi}{\sqrt{\sigma_2}} \begin{pmatrix}
0 & 1 & 0 & 0 \\
-1 & 0 & 0 & 0 \\
0 & 0 & 0 & 0 \\
0 & 0 & 0 & 0
\end{pmatrix}\,, & \qquad &
f'_{ab}{}^2 = \dfrac{-\sin\psi}{\sqrt{\sigma_1}} \begin{pmatrix}
0 & 1 & 0 & 0 \\
-1 & 0 & 0 & 0 \\
0 & 0 & 0 & 0 \\
0 & 0 & 0 & 0
\end{pmatrix}\,,\\
f'_{ab}{}^3 = \dfrac{1}{\sqrt{\sigma_1\sigma_2}}\begin{pmatrix}
0 & 1 & 0 & 0 \\
-1 & 0 & 0 & 0 \\
0 & 0 & 0 & 0 \\
0 & 0 & 0 & 0
\end{pmatrix}\,, & \qquad &
f'_{ab}{}^4 =\begin{pmatrix}
\,\,0\,\, & 0 & 0 & 0 \\
0 & 0 & 0 & 0 \\
0 & 0 & 0 & 0 \\
0 & 0 & 0 & 0
\end{pmatrix} \,. \\
\end{array}
\end{equation}

After these transformations, $\partial$ takes on pseudo-diagonal unit form $\Sigma$. The next step is to implement the procedure for calculating components of $\rhd$ as described in Section \ref{secIV-sum}, after which we impose the conditions derived from the homomorphism property onto the structure constants $\tilde{f}$ and $f$ in adequate ranges. These conditions provide additional relations between the parameters $\sigma_1,\sigma_2, \psi, \theta$.

The Peiffer identity, along with $\g$-equivariance, provides a direct way to calculate $\rhd'_{\ubar{a}\ubar{b}}{}^{c}$ and $\rhd'_{\alpha \ubar{a}}{}^{\ubar{b}}$ using \eqref{ax6bas3} and \eqref{ax5bas2}. What remains is to solve \eqref{ax3bas4}, \eqref{ax4bas9}, \eqref{ax4bas8} for the remaining components of $\rhd'$. First, let us note that barred Greek indices can take only one value, since $p-r=1$. This fact makes \eqref{ax4bas9} trivial, since the commutator of the matrix with itself is trivial. Equation \eqref{ax4bas8} is also trivial, following the same argument and by substituting the appropriate structure constants. The only equation left to solve is \eqref{ax3bas4}. The only choices of indices which give nontrivial equations are $(\bar{\alpha},\ubar{a}, \ubar{b}, \bar{d})=(3,1,2,3)$ and $(\bar{\alpha},\ubar{a}, \ubar{b}, \bar{d})=(3,1,2,4)$, giving rise to
\begin{equation}
    \label{exEqRHD1}
   \cos\psi\sqrt{\sigma_1}\rhd'_{31}{}^{3}-\sin\psi\sqrt{\sigma_2}\rhd'_{32}{}^{3}+\rhd'_{33}{}^{3}=-1 \,,
\end{equation}
and 
\begin{equation}
    \label{exEqRHD2}
    \cos\psi \sqrt{\sigma_1}\rhd'_{31}{}^{4}-\sin\psi\sqrt{\sigma_2}\rhd'_{32}{}^{4}+\rhd'_{33}{}^{4}=0 \,.
\end{equation}
These are two linear, decoupled equations, each containing three variables. This allows us to determine two variables in terms of other four, which remain arbitrary. For notational simplicity, we denote the relevant components of $\rhd'$ as follows:
\begin{equation}
\rhd'_{31}{}^{3}=X_1\,, \qquad \rhd'_{32}{}^{3}=X_2\,,\qquad \rhd'_{33}{}^{3}=X_3\,, \qquad \rhd'_{34}{}^{3}=X_4 \,,
\end{equation}
\begin{equation}
\rhd'_{31}{}^{4}=Y_1\,, \qquad \rhd'_{32}{}^{4}=Y_2\,,\qquad \rhd'_{33}{}^{4}=Y_3\,, \qquad \rhd'_{34}{}^{4}=Y_4\,.
\end{equation}
Note that $X_4$ and $Y_4$ do not appear in (\ref{exEqRHD1}) and (\ref{exEqRHD2}). In other words, we can consider $X_1,X_2, X_4$, as well as $Y_1,Y_2,Y_4$ as free parameters, and solve (\ref{exEqRHD1}) and (\ref{exEqRHD2}) for $X_3$ and $Y_3$ to obtain:
\begin{equation}
X_3=-1-\cos\psi\sqrt{\sigma_1}\,X_1+\sin\psi\sqrt{\sigma_2}\,X_2 \,, \qquad
Y_3=-\cos\psi\sqrt{\sigma_1}\,Y_2+\sin\psi\sqrt{\sigma_2}\,Y_2 \,.
\end{equation}

We are now ready to write explicit matrices of $\rhd'$, adapted to the form (\ref{rhdmatrix}) from Section \ref{secIV-sum}, which are a solution to the system of equations derived from axioms of the differential crossed module:
\begin{gather}
(\rhd'_1)_{a}{}^{b} = 
\left(
\begin{array}{cc|cc} 
0 & 0 & 0 & 0 \\
  \dfrac{\cos{\psi}}{\sqrt{\sigma_2}} & \dfrac{-\sin{\psi}}{\sqrt{\sigma_1}} & \dfrac{1}{\sqrt{\sigma_1\sigma_2}} & 0 \\[8pt]
  \hline
  0 & 0 & 0 & 0 \\
  0 & 0 & 0 & 0
\end{array}
\right)\,, \qquad
(\rhd'_2)_{a}{}^{b}= 
\left(
\begin{array}{cc|cc} 
  \dfrac{-\cos{\psi}}{\sqrt{\sigma_2}} & \dfrac{\sin{\psi}}{\sqrt{\sigma_1}} & \dfrac{-1}{\sqrt{\sigma_1\sigma_2}} & 0 \\
0 & 0 & 0 & 0 \\
  \hline
   0 & 0 &  0 & 0 \\ 
   0 & 0 &  0 & 0 
\end{array}
\right)\,, \\[15pt]
(\rhd'_3)_{a}{}^{b} = 
\left(
\begin{array}{cc|cc}
  -\cos^2{\theta} & \ds\sqrt{\frac{\sigma_1}{\sigma_2}} \dfrac{\sin{2\theta}}{2} & X_1 & Y_1 \\[6pt]
\ds  \sqrt{\frac{\sigma_2}{\sigma_1}} \dfrac{\sin{2\theta}}{2} & -\sin^2{\theta} & X_2 & Y_2 \\[6pt]
  \hline
   0 & 0 & X_3 & Y_3 \\
   0 & 0 & X_4 & Y_4
\end{array}
\right)\,.
\end{gather}

Now, let us turn our attention to the homomorphism axiom, which, in component notation, states that $f'_{\ubar{a}\ubar{b}}{}^{\ubar{c}}=\tilde{f}'_{\ubar{\alpha}\ubar{\beta}}{}^{\ubar{\gamma}}$. Since the structure constants in the new bases take the form involving parameters $\sigma_1,\sigma_2,\theta,\psi$, this equality gives rise to two conditions for the parameters:
\begin{equation}
    \label{cond1}
    \sin\psi =\sigma_1 \sin\theta\,, \qquad
    \cos\psi= \sigma_2 \cos\theta\,.
\end{equation}
We now need to solve these conditions to find relations between $\psi,\theta,\sigma_1,\sigma_2$. Using the trigonometric identities $\sin^2\psi + \cos^2\psi =1$ and $\cos^2\theta = 1 - \sin^2\theta$, we obtain
\begin{equation} \label{cond2}
(\sigma_1^2 - \sigma_2^2) \sin^2 \theta = 1 - \sigma_2^2\,.
\end{equation}
Let us first discuss the case $\sigma_1 \neq \sigma_2$. Solving for the angles, we have
\begin{equation} \label{eq:sinesAndCosinesSolution}
\sin\theta = \lc_1 \sqrt{\frac{1-\sigma_2^2}{\sigma_1^2 - \sigma_2^2}}\,, \qquad
\cos\theta = \lc_2 \sqrt{\frac{\sigma_1^2-1}{\sigma_1^2 - \sigma_2^2}}\,, \qquad
\sin\psi = \lc_1 \sigma_1 \sqrt{\frac{1-\sigma_2^2}{\sigma_1^2 - \sigma_2^2}}\,, \qquad
\cos\psi = \lc_2 \sigma_2 \sqrt{\frac{\sigma_1^2-1}{\sigma_1^2 - \sigma_2^2}}\,,
\end{equation}
where the coefficients $\lc_1 = \pm 1$ and $\lc_2 = \pm 1$ count four distinct solutions of the system (\ref{cond1}). Parameters $\sigma_1$ and $\sigma_2$ remain arbitary, as long as $\sigma_1 \neq \sigma_2$ and they belong to the following domains:
\begin{equation}
\sigma_1 \in (0,1] \,, \qquad \sigma_2 \in [1,+\infty) \,, \qquad \text{ or } \qquad
\sigma_2 \in (0,1] \,, \qquad \sigma_1 \in [1,+\infty) \,.
\end{equation}
Since the components of $\partial$, $\rhd'$ and the transformation matrices between the old and new bases $D_2 V^T$ and $D_1^{-1} U^T$ depend only on the sines and cosines of angles $\theta$ and $\psi$, it is not necessary to solve (\ref{eq:sinesAndCosinesSolution}) for the angles themselves. Instead, (\ref{eq:sinesAndCosinesSolution}) can be used directly to eliminate the angle dependence of all mentioned quantities, expressing them only in terms of $\sigma_1$, $\sigma_2$, $\lc_1$ and $\lc_2$.

Let us now discuss the case $\sigma_1 = \sigma_2$ in (\ref{cond2}), which then reduces to the statement $\sigma_1 = \sigma_2 = 1$, since the singular values are always strictly positive. Substituting this back in (\ref{cond1}), we obtain
\begin{equation}
\psi = \theta + 2k\pi\,, \qquad k\in\celi\,.
\end{equation}
Again, since all relevant quantities depend only on sines and cosines of the two angles, dependence on the period counter $k$ can be ommited. Therefore, in this case, the solution of (\ref{cond1}) is given as:
\begin{equation}
 \sigma_1=1\,, \qquad \sigma_2 = 1\,, \qquad \psi = \theta\,,
\end{equation}
while the parameter $\theta\in [0,2\pi)$ remains arbitrary.

At this point we have satisfied all axioms of a differential crossed module, and the only remaining step is to substitute the solution of the system (\ref{cond1}) back into the expressions for $\rhd'$, $D_2 V^T$ and $D_1^{-1} U^T$. Reverting back to the original bases of $\g$ and $\h$, the components of $\rhd$ can be obtained from the components of $\rhd'$ via the inverse transformation of the bases.

The results, expressed in the original bases, are as follows. The homomorphism $\partial$ has the following matrix form, obtained from (\ref{eq:PartialMatrixForm}):
\begin{equation}
    \partial= \begin{pmatrix}
\sigma_1\sigma_2 & 0 & 0\\
\lambda & 1 & 0\\
0 & 0 & 0\\
0 & 0 & 0  
\end{pmatrix}\,,
\end{equation}
where
\begin{equation}
\lambda \equiv \sgn(\sigma_1 - \sigma_2) \,\lc_1 \lc_2 \sqrt{(1-\sigma_2^2)(\sigma_1^2-1)}\,.
\end{equation}
This form of $\partial$ holds for both the case $\sigma_1\neq \sigma_2$, and for the case $\sigma_1 = \sigma_2 = 1$. The matrix form of $\rhd$ becomes:
\begin{gather}
(\rhd_1)_{a}{}^{b} = \frac{1}{\sigma_1\sigma_2}
\left(
\begin{array}{cc|cc} 
  0 & 0 & 0 & 0 \\ 
  1 & 0 & 1 & 0 \\ 
  \hline
  0 & 0 & 0 & 0 \\ 
  0 & 0 & 0 & 0 
\end{array}
\right)\,, \qquad
(\rhd_2)_{a}{}^{b}= -\frac{1}{\sigma_1\sigma_2}
\left(
\begin{array}{cc|cc} 
  \sigma_1\sigma_2 & 0 & \sigma_1\sigma_2 & 0 \\ 
   \lambda & 0 &  \lambda & 0 \\ 
  \hline
   0 & 0 &  0 & 0 \\ 
   0 & 0 &  0 & 0 
\end{array}
\right)\,, \\[15pt]
(\rhd_3)_{a}{}^{b} = -\frac{1}{\sigma_1\sigma_2}
\left(
\begin{array}{cc|cc}
 \sigma_1\sigma_2  & 0 & \tilde{X}_1 & \tilde{Y}_1  \\
   \lambda & 0 & \tilde{X}_2 & \tilde{Y}_2 \\
  \hline
  0 & 0 & -1-\tilde{X}_1 & - \tilde{Y}_1 \\
  0 & 0 & X_4 & Y_4 \\
\end{array}
\right)\,,
\end{gather}
where $\tilde{X}_1,\tilde{X}_2,X_4,\tilde{Y}_1,\tilde{Y}_2,Y_4 \in \realni$. As in the case of $\partial$, the above matrix form for $\rhd$ holds both for the case $\sigma_1\neq \sigma_2$ and for the case $\sigma_1 = \sigma_2 = 1$.

To conclude, we have demonstrated the method provided in Section \ref{secIV}, and explicitly constructed the differential crossed module, for the choice of algebras $\g$ and $\h$ as given at the beginning of this Section. Both algebras are non-Abelian, and the obtained homomorphism $\partial$ and the action $\rhd$ are both nontrivial, in the ``genuine'' sense, as discussed at the end of Subsection \ref{secIIb}, and at the end of Section \ref{secIII}.

\section{\label{secVII}Conclusions}

\subsection{\label{secVIIa}Summary of the results}

Let us summarize the obtained results. After reviewing the state of the art and introducing standard definitions of relevant algebraic structures in Section \ref{secII}, in Section \ref{secIII} we have proved the Theorem, which states that $\im \partial$ is an ideal in $\g$, that $\ker \partial$ is an Abelian ideal in $\h$, and that $\rhd$ has a suitably restricted domain and codomain, namely that the action of $\im\partial$ onto $\ker\partial$ is trivial, and that the action of $\g$ onto $\ker\partial$ remains in $\ker\partial$. The Theorem represents the first main result of the paper. We also note that some of the statements of the Theorem can be found in \cite{Wagemann2005}, stated as a remark without proof. In Section \ref{secIV}, we have exploited the freedom of the choice of basis to put $\partial$ into the pseudo-diagonal unit form, which has greatly simplifed the analysis of the axioms. Most of the axioms were then solved in full, while the remaining axioms have reduced to only three nontrivial equations, (\ref{reprhd}), (\ref{linearhdis}) and (\ref{lineargdis}). Equation (\ref{reprhd}) is quadratic, and is solved by choosing a representation of $\coker\partial$ on $\ker\partial$, while (\ref{linearhdis}) and (\ref{lineargdis}) are linear, and are solved using the Moore-Penrose method. This algorithm for solving the axioms represents the second main result of the paper. In Section \ref{secV} we have used all previous results to discuss the classification of differential crossed modules, based on the rank of $\partial$, discussing cases $r=0$, $r=1$, and $r\geq 2$. Finally, in Section \ref{secVI} we have constructed an example class of ``genuine'' differential crossed modules, choosing $\g$ as the Borel subalgebra of $\mathfrak{gl}(2)$, and $\h$ as an extended affine algebra based on $\mathfrak{aff}(1)$. Both maps $\partial$ and $\rhd$ are nontrivial, containing a number of free quantities parametrizing the class. This represents the third main result of the paper.

\subsection{\label{secVIIb}Discussion}

In light of the obtained results, there are several topics that need to be discussed. First, looking at our Theorem, one should always be aware of the distinction between the notion of a vector subspace of an algebra, and the notion of a subalgebra of an algebra. Namely, the decomposition (\ref{decomposition}) holds only at the level of vector subspaces, but not at the level of subalgebras of $\g$ and $\h$. This is specifically important in the case of $\coker\partial$, which is an algebra in itself, but is not a subalgebra of $\g$, despite being its vector subspace. The structure constants that $\g$ induces on $\coker\partial$ are different from the structure constants of $\coker\partial$ viewed as an algebra. In general, the only subalgebras in the decomposition (\ref{decomposition}) are $\im\partial$ and $\ker\partial$, as stated by the Theorem, while $\mathfrak{o}_r$ and $\coker\partial$ are not.

Next, we should emphasize that, while $\partial:\h \to\g$ may have a nontrivial kernel, its restriction $\partial: \mathfrak{o}_r \to \im\partial$ represents an isomorphism between vector subspaces $\mathfrak{o}_r$ and $\im\partial$. Consequently, the homomorphism axiom requires that certain subsets of structure constants of $\h$ and $\g$ must be mutually equal, in a basis where $\partial$ is in pseudo-diagonal unit form, see (\ref{ax1basponovo}). Thus, the algebras $\g$ and $\h$ cannot be chosen to be completely different. In principle, their common vector subspace and the corresponding values of structure constants ought to reflect some physical property, in a given context of physical interpretations of $\g$ and $\h$. This physical property should be identified for each particular choice of $\g$ and $\h$ and their interpretation. Additionally, the isomorphism between the subspaces also enforces (via the $\g$-equivariance and Peiffer identity axioms) that certain parts of the action $\rhd$ must encode the structure constants of $\g$ and $\h$, equations (\ref{ax6bas3ponovo}) and (\ref{ax5bas2ponovo}). This property also ought to have a physical interpretation.

The above relations between $\g$ and $\h$ represent necessary, but not sufficient conditions for the compatibility of their choices. There are additional compatibility conditions that must also be satisfied, and they are encoded in equations (\ref{condition1}) and (\ref{condition2}), which represent solvability requirements for the Moore-Penrose method. As commented at the end of Section \ref{secIV}, these conditions are highly nontrivial, polynomial in structure constants, and can only be verified on a case by case basis. In principle, one may expect that even these additional restrictions reflect some physical property of the interpretation assigned to $\g$ and $\h$.

Finally, several special classes of differential crossed modules arise for specific types of Lie algebras $\g$ and $\h$ for which a differential crossed module can always be constructed, as discussed throughout Section \ref{secV}. Aside from the trivial case $r=0$, such a construction is always possible when: (i) $\h$ is an Abelian Lie algebra, (ii) $\h$ is a simple or semisimple Lie algebra, (iii) $\g$ is a simple or semisimple Lie algebra, or (iv) the dimension of either $\g$ or $\h$ is equal to the rank of $\partial$. These classes can serve as a starting point for constructing further ``genuine'' examples, particularly in cases (iii) and (iv), where $\g$ or $\h$ can be chosen as some extensions of corresponding algebras. This observation may prove valuable in the context of physical theories associated with such crossed modules, as well as for the physical interpretation of their components.

\subsection{\label{secVIIb2}Future lines of investigation}

The results presented in this paper suggest several natural directions for future investigation. First, the classification and the algorithm for construction, developed for crossed modules, can be generalized to higher categorical structures such as $2$-crossed modules and $3$-groups \cite{Picken}, by exploiting the known fact that a $2$-crossed module contains a crossed module as a substructure.

Second, it would be interesting to construct an explicit $2BF$ action associated with a ``genuine'' differential crossed module and examine whether the resulting theory admits a clear physical interpretation. This can be done either for the example constructed in Section \ref{secVI}, or some other example constructed via the same method using some naturally chosen Lie algebras $\mathfrak{g}$ and $\mathfrak{h}$, based on their known physical interpretation.

Third, our basis-dependent techniques could be extended to pre-crossed modules and related algebraic structures. Specifically, given the known equivalence between strict Lie $2$-algebras and $2$-term $L_\infty$-algebras \cite{BaezCrans}, one can leverage our classification and construction procedure to classify and explicitly construct $L_\infty$-algebras in the $n=2$ case, and potentially extend these methods toward a broader classification of higher $L_\infty$-algebras.

\acknowledgments

The authors would like to thank Pavle Stipsi\'c and Mihailo \Dj or\dj evi\'c for valuable discussions and suggestions.

\medskip

This research was supported by the Ministry of Education, Science, and Technological Development of the Republic of Serbia (MPNTR).

\appendix

\section{\label{app:a}Singular value decomposition}

Singular value decomposition (SVD) is a matrix factorization method defined over $\mathbb{R}$ or $\mathbb{C}$ \cite{HornJohnson2012,Strang2016}. In the case of a square matrix over $\mathbb{R}$, this decomposition resolves a linear transformation into three elementary geometric operations: a rotation (or reflection), a coordinate rescaling, and another rotation (or reflection). In general, the singular value decomposition of a $\kompleksni$-valued matrix $A$ of dimension $m \times n$ is a factorization of the form
\begin{equation}
    \label{svdeq1}
    A = U \Sigma V^{\dagger}\,,
\end{equation}
where $U$ is an $m \times m$ unitary matrix, $\Sigma$ is an $m \times n$ quasi-diagonal matrix with real non-negative entries on its main diagonal, and $V$ is an $n \times n$ unitary matrix. When $A$ is a $\realni$-valued matrix, $U$ and $V$ reduce to orthogonal matrices, and the Hermitian conjugate $V^{\dagger}$ reduces to the transpose $V^{T}$. The nonzero diagonal entries of $\Sigma$, denoted $\sigma(i)$ for $i \in\{ 1, \dots, r\}$, are called the \emph{singular values} of $A$. They are the positive square roots of the nonzero eigenvalues of $A^{\dagger}A$, or equivalently of $AA^{\dagger}$, and their number $r$ equals the rank of $A$.

The singular value decomposition is not unique in general. However, one can always arrange the rows of $U^{\dagger}$ and columns of $V$ so that the singular values appear in non-increasing order, $\sigma(1) \geqslant \sigma(2) \geqslant \dots \geqslant \sigma(r) > 0$. Under this convention, the matrix $\Sigma$ is uniquely determined by $A$, whereas $U$ and $V$ remain non-unique (for instance, due to phase or rotational freedom in subspaces corresponding to degenerate or zero singular values). Let $A$ be an $m \times n$ matrix of rank $r$, with singular values ordered in non-increasing fashion. Then the columns of $U$ and $V$ provide orthonormal bases for the four fundamental subspaces associated with $A$ \cite{Strang2016}:
\begin{itemize}
    \item the first $r$ columns of $U$ form an orthonormal basis for the column space (image) of $A$,
    \item the last $m-r$ columns of $U$ form an orthonormal basis for the null space (kernel) of $A^{\dagger}$,
    \item the first $r$ columns of $V$ form an orthonormal basis for the column space (image) of $A^{\dagger}$,
    \item the last $n-r$ columns of $V$ form an orthonormal basis for the null space (kernel) of $A$.
\end{itemize}

As an illustrative example of SVD, let $A$ be the $2 \times 3$ real matrix
\begin{equation}
A = \begin{pmatrix}
1 & 0 & 1 \\
-1 & 1 & 0
\end{pmatrix}\,.
\end{equation}
Its singular value decomposition $A = U \Sigma V^{T}$ is given by
\begin{equation}
U = \frac{1}{\sqrt{2}} \begin{pmatrix}
1 & 1 \\
-1 & 1
\end{pmatrix}\,, \qquad
\Sigma = \begin{pmatrix}
\sqrt{3} & 0 & 0 \\
0 & 1 & 0
\end{pmatrix}\,, \qquad
V = \frac{1}{\sqrt{6}} \begin{pmatrix}
2 & 0 & -\sqrt{2} \\
-1 & \sqrt{3} & -\sqrt{2} \\
1 & \sqrt{3} & \sqrt{2}
\end{pmatrix}\,.
\end{equation}

\section{\label{app:b}Moore-Penrose inverse}

The Moore-Penrose inverse (or pseudoinverse) of a matrix $A$ generalizes the notion of ordinary matrix inverse to arbitrary rectangular and singular matrices. Its existence, uniqueness, and defining algebraic relations are established in \cite{Penrose1955}.

For any $m \times n$ matrix $A$ over $\mathbb{R}$ or $\mathbb{C}$, the system of matrix equations
\begin{equation}
\label{eqmp1}
        A X A = A\,,
\end{equation}
\begin{equation}
\label{eqmp2}
        X A X = X\,,
\end{equation}
\begin{equation}
\label{eqmp3}
        (A X)^{\dagger} = A X\,,
\end{equation}
\begin{equation}
\label{eqmp4}
        (X A)^{\dagger} = X A\,,
\end{equation}
has a unique $n \times m$ solution $X$. The unique solution of equations (\ref{eqmp1})--(\ref{eqmp4}) is called the \emph{Moore--Penrose inverse} of $A$ and is denoted by $A^{\sharp}$. In terms of the singular value decomposition $A = U \Sigma V^{\dagger}$ from Appendix~\ref{app:a}, it is explicitly given by $A^{\sharp} = V \Sigma^{\sharp} U^{\dagger}$, where $\Sigma^{\sharp}$ is the $n \times m$ quasi-diagonal matrix obtained by transposing $\Sigma$ and replacing each nonzero singular value $\sigma(i)$ with its reciprocal $1/\sigma(i)$. Aside from the defining relations (\ref{eqmp1})--(\ref{eqmp4}), $A^{\sharp}$ also satisfies the identities
\begin{equation}
    \label{eqmp5}
    A^{\sharp} (A^{\sharp})^{\dagger} A^{\dagger} = A^{\sharp} = A^{\dagger} (A^{\sharp})^{\dagger} A^{\sharp}\,,
\end{equation}
\begin{equation}
    \label{eqmp6}
    A^{\sharp} A A^{\dagger} = A^{\dagger} = A^{\dagger} A A^{\sharp}\,.
\end{equation}

Using (\ref{eqmp1})--(\ref{eqmp4}), one can prove the following three fundamental results regarding linear matrix equations. First, a necessary and sufficient condition for the matrix equation $A X B = C$ to admit a solution is
    \begin{equation}
    \label{eqmp15}
        A A^{\sharp} C B^{\sharp} B = C\,.
    \end{equation}
    When this condition holds, the general solution is given by
    \begin{equation}
        \label{eqmp16}
        X = A^{\sharp} C B^{\sharp} + Y - A^{\sharp} A Y B B^{\sharp}\,,
    \end{equation}
    where $Y$ is an arbitrary matrix of appropriate dimensions. In particular, if $A$ and $B$ are square and nonsingular, then $A^{\sharp} = A^{-1}$ and $B^{\sharp} = B^{-1}$, so the Moore--Penrose inverse coincides with the ordinary inverse and the solution reduces uniquely to $X = A^{-1} C B^{-1}$.

Second, setting $B = \one$, a necessary and sufficient condition for the linear system $A x = c$ to admit a solution is
   \begin{equation}
       A A^{\sharp} c = c\,,
   \end{equation}
   or equivalently $(\one - A A^{\sharp}) c = 0$. When this condition is satisfied, the general solution is given by
    \begin{equation}
        x = A^{\sharp} c + (\one - A^{\sharp} A) y\,,
    \end{equation}
    where $y$ is an arbitrary vector of appropriate dimension.

Third, a necessary and sufficient condition for the pair of matrix equations $A X = C$ and $X B = D$ to admit a common solution is that each equation is individually consistent (namely, $A A^{\sharp} C = C$ and $D B^{\sharp} B = D$) and the compatibility condition
    \begin{equation}
        A D = C B
    \end{equation}
    is satisfied. When these conditions hold, the general common solution is given by
    \begin{equation}
        X = A^{\sharp} C + D B^{\sharp} - A^{\sharp} A D B^{\sharp} + (\one - A^{\sharp} A) Y (\one - B B^{\sharp})\,,
    \end{equation}
    where $Y$ is an arbitrary matrix of appropriate dimensions. In all of the above, setting $Y = 0$ yields a particular solution to the system of equations.

\end{document}